%% file: main.tex
\documentclass[final,onefignum,onetabnum]{siamonline250211}
\newcommand{\CombinedManuscript}{}
\input{shared}
\makeatletter
\renewcommand\append[2][?]{%
  \def\@currentlabelname{#2}%
  \refstepcounter{section}%
  {\par\addvspace{\@sectionspace}%
   \color{header1}\reset@font\normalsize\HLtext\appendixname\ \thesection. #2\@mypunct{} }%
  \addcontentsline{toc}{section}{\appendixname~\thesection. #2}%
  \gobblepars
}
\makeatother
\hypersetup{pdftitle={Forecasting Index Rebalancing with Private Inventories}}
\begin{document}
\maketitle
\begin{abstract}
\input{sections/abstract}
\end{abstract}
\input{sections/introduction}
\input{sections/literature}

\input{sections/model}
\input{sections/equilibrium}

\input{sections/certificate}

\input{sections/numerics}
\input{sections/empirical}
\input{sections/conclusion}

\clearpage
\appendix
These materials give the equilibrium and forecast-loss proofs, the simulation design, and the empirical methods.
\input{sections/notation_appendix}
\input{sections/static_proof}
\input{sections/market_cap_proofs}
\input{sections/region_proofs}
\input{sections/noisy_execution_appendix}
\input{sections/certificate_appendix}
\input{sections/accuracy_appendix}
\input{sections/computation_appendix}
\input{sections/identification_appendix}
\input{sections/empirical_appendix}

\bibliographystyle{siamplain}
\bibliography{references}
\end{document}

%% file: shared.tex
\input{preamble}
\input{results/msci_flow/flow_statistics.tex}

\input{results/price_only/price_statistics.tex}
\headers{Forecasting Index Rebalancing}{Working manuscript}
\title{Forecasting Index Rebalancing with Private Inventories}
\author{Khizar Qureshi\thanks{Stanford University (\email{kqureshi@stanford.edu}).}
  \and Jose Blanchet\thanks{Stanford University (\email{jose.blanchet@stanford.edu}).}}
\date{\today}
\hypersetup{pdfsubject={Index Rebalancing with Private Inventories},
  pdfkeywords={index rebalancing, market capitalization, private inventories, Bayesian equilibrium, forecast error},
  pdfdisplaydoctitle=true}

%% file: preamble.tex
\usepackage[T1]{fontenc}
\usepackage{lmodern,microtype}
\usepackage{amssymb,mathtools,bm}
\usepackage{booktabs,tabularx,array,longtable}
\usepackage{etoolbox}
\makeatletter
\patchcmd{\LT@makecaption}{#2: }{#2. }{}{}
\patchcmd{\LT@makecaption}{#2: }{#2. }{}{}
\makeatother
\usepackage{enumitem,needspace,placeins}
\setlist[enumerate]{leftmargin=.5in}
\setlist[itemize]{leftmargin=.5in}
\newcommand{\E}{\mathbb E}
\newcommand{\R}{\mathbb R}
\newcommand{\F}{\mathcal F}
\newcommand{\Reg}{\operatorname{Reg}}
\newcommand{\Var}{\operatorname{Var}}

\newcommand{\diag}{\operatorname{diag}}
\newcommand{\1}{\mathbf 1}

\newsiamremark{assumption}{Assumption}
\newsiamremark{remark}{Remark}
\crefname{assumption}{Assumption}{Assumptions}
\allowdisplaybreaks[2]
\hypersetup{pdfauthor={}}
\makeatletter
\renewcommand{\@biblabel}[1]{[\siamprelabel#1]}
\makeatother

\newcommand{\suppsection}{\ifdefined\CombinedManuscript Appendix\else Supplementary section\fi}
\newcommand{\proofmaterials}{\ifdefined\CombinedManuscript appendices\else supplementary materials\fi}

%% file: results/msci_flow/flow_statistics.tex
\newcommand{\FlowCompleteCycles}{15}
\newcommand{\FlowCompletedTargets}{339}

\newcommand{\FlowPhasePathReduction}{77.3}
\newcommand{\FlowPhaseEndpointCorrelation}{0.964}
\newcommand{\FlowPhaseDailyRMSE}{1.526}
\newcommand{\FlowPhasePathRMSE}{2.045}
\newcommand{\FlowPhaseEndpointRMSE}{1.390}
\newcommand{\FlowLatentPathReduction}{78.6}
\newcommand{\FlowLatentEndpointCorrelation}{0.982}
\newcommand{\FlowLatentDailyRMSE}{1.543}
\newcommand{\FlowLatentPathRMSE}{1.983}

\newcommand{\FlowZeroDailyRMSE}{1.113}
\newcommand{\FlowZeroPathRMSE}{4.289}

%% file: results/price_only/price_statistics.tex
\newcommand{\PriceDailyARPercent}{-0.49}
\newcommand{\PriceDailyFilterPercent}{-1.52}
\newcommand{\PriceFilterDifference}{0.0146}
\newcommand{\PriceFilterCILow}{-0.0268}
\newcommand{\PriceFilterCIHigh}{0.0526}
\newcommand{\PriceClockEndpointDifference}{-1.164}
\newcommand{\PriceClockEndpointCILow}{-2.333}
\newcommand{\PriceClockEndpointCIHigh}{-0.179}
\newcommand{\PriceNullZeroDaily}{1.038}
\newcommand{\PriceNullFilterDaily}{1.082}
\newcommand{\PriceNullZeroPath}{11.752}
\newcommand{\PriceNullFilterPath}{8.070}
\newcommand{\PriceNullEndpointMedian}{0.950}
\newcommand{\PriceNullEndpointLow}{0.836}
\newcommand{\PriceNullEndpointHigh}{0.985}
\newcommand{\PriceObservedEndpointCorrelation}{0.965}

%% file: sections/abstract.tex
Index rebalancing changes the stocks in an index or their weights. In turn, funds that track it trade after the change announcement. These changes give traders a chance to profit by getting ahead of the funds. Consider two traders who trade twice and then must close their positions. Each knows its own initial holdings but learns about its rival's from observed orders. Public forecasts of index membership guide their views of future returns. We construct two perfect Bayesian equilibria. We measure forecast loss by the reduction in expected net cost when one trader corrects orders based on a wrong forecast. The rival keeps its rules for trades and for inferring holdings. As the share of price impact that lasts to the next trade nears a threshold set by costs, small errors in the current return forecast can call for large trade changes and gains in one equilibrium. The other does not show this effect. This contrast holds near the threshold under small changes in common costs or small Gaussian execution noise. We derive exact gains and the best initial trade change subject to a size limit. We test post-announcement return forecasts with estimates of MSCI flows and stock returns over fifteen US review cycles, keeping calibration fixed from training data. Daily forecasts, added over time, track cumulative returns closely.

%% file: sections/introduction.tex
\section{Introduction}\label{sec:introduction}
Index rebalancing changes an index's constituents or their weights, requiring funds that track it to adjust their holdings. Consider the following hypothetical review. By August 1, an index provider has published its membership rule and the dates of its next review.  Suppose a stock qualifies for inclusion if its market cap is at least \$10 billion at the close of September 1. September 1 is called the reference date, $R$. It identifies the market observations used to determine membership under the rule. More generally, the rules may specify a reference window instead of a single date. On September 15, the announcement date, $A$, the provider publishes the revised membership. The changes take effect at the close of September 30, the implementation date, $E$. Tracking funds trade around September 30, with many deliberately trading to track the new composition immediately after $E$. In this hypothetical rule, all three dates and the selection criterion are known in advance.

Anticipating these portfolio adjustments is an economically important strategy. Arbitrageurs seek to profit by buying likely additions or selling likely deletions ahead of the corresponding index-fund trades. MSCI, whose reviews we study empirically, conducts quarterly reviews in February, May, August, and November \cite{msci2023qcir,msci2026gimi}. For example, MSCI announced its August 2026 review results on August 12, with the changes taking effect at the close of August 31, almost three weeks later \cite{msci2026reviewcalendar,msci2026augustreview}. The financial stakes are substantial. Bloomberg News reported that two Millennium teams specializing in index rebalancing earned approximately \$3.7 billion in June 2026 \cite{bloomberg2026millennium}.\footnote{The report covers several June events, including quarter-end multiasset rebalances.}

Before $R$, an arbitrageur chooses a position using a forecast of the review outcome and revises that position as capitalization or review news arrives. The price effects of index demand and the turnover costs borne by index investors are documented by Greenwood~\cite{greenwood2005} and Petajisto~\cite{petajisto2011}. We study how errors in the probability of selection at $R$ affect the value of a corrective trade when competitors infer holdings from orders.

Public forecasts and private trading needs already play important roles in strategic execution. Qureshi~\cite{qureshi2026committed} studies how public information changes an institution's execution expenditure when other traders choose whether to supply inventory. Fiechtner and Blanchet~\cite{fiechtnerblanchet2026index} construct closed-loop equilibria for index reconstitution in continuous-time, multiasset games. In strategic execution, traders learn about others' unobserved trading needs from market activity. For example, Moallemi, Park, and Van Roy~\cite{moallemi2012} study an arbitrageur who infers a trader's liquidation position from price movements, while Chen et~al.~\cite{chen2022} study how investors learn about aggregate trading demand when individual trading targets are private. Our question concerns the gain available to one trader who corrects a public forecast while its rival continues to infer inventory from the resulting order. This comparison requires the rival's response to a deviation, as well as the equilibrium orders themselves.

Two arbitrageurs trade at calendar times $t_0$ and $t_1$ and must liquidate their remaining positions at $t_2$. To make the timing concrete, in our hypothetical example take $t_0$ to be August 31 morning, $t_1$ September 2 morning, and $t_2$ October 1 morning. The sequence is then
\[
 t_0<R<t_1<A<E<t_2.
\]
The first trade uses a forecast of index membership. By the second trade, the public selection rule and the observed September 1 closing capitalization determine membership, although the September 15 announcement and September 30 implementation are still ahead. The traders liquidate on October 1, after implementation.

Each trader knows its own initial inventory exactly. Both know the prior distributions of the two inventories, but neither initially observes the rival's holding. For concreteness, take independent Gaussian inventories with publicly known means and variances, independent of public selection news. These prior distributions describe uncertainty about competitors' positions. The membership probability describes uncertainty about selection.

Benchmark returns are price changes attributed to anticipated index demand. We postulate the size and time profile of this effect separately from strategic trading impact, and combine that profile with the public membership probability to obtain expected returns. The order at $t_0$ determines the position held over $[t_0,t_1]$, August 31--September 2. The order at $t_1$ adjusts the position held over $[t_1,t_2]$, September 2--October 1. Liquidation is compulsory at $t_2$. The first interval contains $R$, when membership becomes known. The second contains $A$ and $E$. The decision at $t_0$ therefore uses a membership forecast, while the decision at $t_1$ uses the known outcome.

Each trader minimizes expected total cost net of expected benchmark gains on the positions held.\footnote{Costs comprise temporary execution costs and aggregate-impact costs, penalties on post-trade inventories, and compulsory liquidation costs at $t_2$.} Both face the same cost coefficients. We use linear transient price impact for their orders, as in Schied and Zhang~\cite{schied2019}. Price pressure is the signed price displacement due to accumulated aggregate trading impact from both arbitrageurs' net orders. This displacement can persist after execution and decay between trading dates. Multiplying the total displacement immediately after trading (existing pressure plus the impact of new orders) by $\rho\in[0,1]$ gives the residual displacement immediately before the next trading date.

We seek perfect Bayesian equilibria. At $t_0$, each trader conjectures the rival's entire two-date policy. The rival's first order is affine in its initial inventory. Its second is affine in its actual holding, observed first orders, the public expected benchmark return over $[t_1,t_2]$, and remaining price displacement. The trader chooses its first order anticipating its own second decision and the rival's inference and response. At both $t_0$ and $t_1$, orders are submitted simultaneously and observed only afterward. Before choosing at $t_1$, both traders observe the earlier orders and current public news. The order at $t_1$ must minimize remaining expected net cost given the trader's actual holding and information then available, including after a different first order. Equilibrium requires these optimal policies to reproduce the conjectured policies, with beliefs obtained through Bayes' rule.

We consider initial-order rules with a common nonzero slope. An additional unit of inventory changes either trader's order by the same amount, although order levels can differ. When traders follow these rules, exact observation of first orders reveals their initial inventories.

For clarity, we present the model without execution noise. The local forecast-sensitivity mechanism persists under sufficiently small Gaussian execution noise (Proposition~\ref{prop:noisy-local}).

We measure forecast loss by the reduction in expected net cost available to one trader from revising orders computed with inaccurate public forecasts. We evaluate both the prescribed and revised orders using the same return model and its correct forecasts. The rival retains its trading and inventory-inference rules, while its second order responds to the changed history. This comparison does not recompute a joint equilibrium.

Under the reference costs in \eqref{region:normalization}, two constructed equilibria coexist when price-impact persistence exceeds a threshold $\rho_c$. Along one, a small current-return forecast error can justify increasingly large corrections as $\rho$ decreases toward $\rho_c$. Yet both traders' mean orders respond regularly when they jointly revise that forecast. The other equilibrium remains strict throughout $0\leq\rho\leq1$ and does not exhibit this boundary amplification.

To construct these equilibria, fix candidate rival rules and an initial order at $t_0$. After a deviation, the trader uses its actual holding while the rival responds to the holding inferred from the deviating trader's first order. Find the best second order at $t_1$ for each possible history and substitute it into the initial expected net cost. This gives a quadratic cost function of the first order. Requiring best responses and Bayesian inference to reproduce the candidate policies and beliefs yields, at the reference costs, a quadratic equation for the common inventory-response slope. Above $\rho_c$, its two admissible solutions produce the two equilibria. The resulting cost comparison verifies optimality against all admissible unilateral strategies, including non-affine deviations (Proposition~\ref{prop:region-verification}). The cost curvature measures the penalty for changing the initial order while responding optimally afterward. It tends to zero along the sensitive equilibrium and stays bounded away from zero along the other. This same cost calculation gives the exact forecast loss.

\Needspace{5\baselineskip}
Our contributions are as follows.
\begin{itemize}
\item
We characterize the two equilibria and show that their coexistence and contrasting forecast sensitivities persist locally under small changes in the traders' common cost coefficients (Theorems~\ref{thm:region-classification} and~\ref{thm:region-persistence}).

\item
We derive the exact gain from correcting public forecasts (Theorem~\ref{cert:two_date}). For our capitalization model, we obtain sharp worst-case trading-loss bounds for errors in the logarithmic capitalization gap from the selection threshold (Corollary~\ref{cor:cap-error}). We also derive the optimal adjustment to a trader's initial order subject to a budget constraint on the adjustment size, together with the resulting gain (Proposition~\ref{prop:bounded_gain}).

\item
We evaluate post-announcement return forecasts using estimates of MSCI rebalance flows matched to stock returns (Section~\ref{sec:empirical}). We examine fifteen US review cycles from February 2023 through August 2026, keeping calibration fixed from training data. Accumulated daily forecasts closely track cumulative returns (Figure~\ref{fig:msci_flow_paths}).
\end{itemize}

Numerical examples quantify how equilibrium selection changes the gains from correcting forecasts (Section~\ref{sec:numerics}).

Section~\ref{sec:literature} develops the comparison with related work. Section~\ref{sec:model} specifies the capitalization prior and trading game. Section~\ref{sec:equilibrium} establishes the equilibrium results, and Section~\ref{sec:bayes_certificate} derives the forecast-loss formulas. Sections~\ref{sec:numerics} and~\ref{sec:empirical} present the numerical illustrations and empirical evaluation. The \proofmaterials{} provide the proofs and implementation details.

%% file: sections/literature.tex
\section{Related literature}\label{sec:literature}
Recent index-rebalancing models make distinct aspects of the trading problem
explicit. Qureshi~\cite{qureshi2026committed} studies how public forecasts of a
committed adjustment change an institution's expenditure when inventory
suppliers can choose whether to participate. Fiechtner and
Blanchet~\cite{fiechtnerblanchet2026index} construct continuous-time, multiasset
closed-loop equilibria around an indexer's prescribed execution schedule.
Our comparison holds participation and the rival's assessment fixed and asks
how much one trader can gain by correcting a public forecast. The economic
channel is inventory inference after a changed order. Mean equilibrium orders
can remain regular even as the deviator's profiled objective loses curvature.
This distinction supplements the inventory-learning mechanisms of
Moallemi, Park, and Van Roy~\cite{moallemi2012},
Chen et~al.~\cite{chen2022}, and van Kervel
et~al.~\cite{vankervel2023}. It is not a general claim that private trading needs
or inference from order flow are new. Exact revelation allows us to verify the
stated two-date family for independent full-support priors beyond the Gaussian
case. The execution-noise extension provides a local comparison in which
residual inventory uncertainty remains.

The decision cost of forecast error also has established antecedents.
Noorian and Leong~\cite{noorian2017} obtain an explicit forecast-error cost
formula in finite-horizon linear-quadratic control, while Elmachtoub and
Grigas~\cite{elmachtoub2022} evaluate predictions through their induced
optimization decisions. De Chalendar and Glynn~\cite{dechalendar2021} impose
dynamic consistency between forecasts and the state being forecast.
Our public inclusion process likewise remains the conditional probability of
a fixed review event.
The contribution here is the dependence of the exact loss on a strategic
inventory-inference rule and the selected equilibrium branch. Its vanishing
curvature produces a sharp linear error envelope under a finite correction
limit.

The capitalization prior uses a correlated log ratio \cite{margrabe1978} under the physical selection law. The strategy and belief calculation follows signaling-game methods \cite{vasal2021}. We classify an exactly revealing family and establish a local Gaussian execution-noise extension.

Liquidity recovery and strategic competition are studied by Obizhaeva and Wang~\cite{obizhaeva2013}, Schied and Zhang~\cite{schied2019}, and Neuman and Vo{\ss}~\cite{neuman2023}. Campbell and Nutz~\cite{campbell2026} examine existence and regularization in continuous time. Our boundary concerns unilateral curvature despite positive temporary costs and regular mean orders. Decision-based forecast evaluation \cite{noorian2017,elmachtoub2022} then gives loss weights that include strategic inference. The MSCI conditional-mean comparisons use squared error \cite{gneiting2011}.

%% file: sections/model.tex
\Needspace{6\baselineskip}
\section{Index rebalancing and private inventories}\label{sec:model}
\input{sections/market_cap_prior}

\subsection{Arbitrageurs and execution blocks}
There is one stock exposed to an index review and $N$ strategic arbitrageurs. Each arbitrageur enters with a signed position, can trade at blocks $t=0,\ldots,T-1$, and must liquidate at $T$. A positive order is a purchase. From this subsection onward, $t$ indexes trading blocks. In Section~\ref{sec:capitalization-prior}, it denotes calendar time. The block-indexed information $\F_r$ is the calendar-time information at $t_r$. The event dates $R,A,E$ remain calendar dates and need not coincide with a trading block. Inventories and orders are real-valued and use a fixed quantity unit. Price increments use a fixed price unit, and costs use their product.

The two-date game represents two blocks for adjusting rebalance positions before a common liquidation deadline. Public capitalization or review news can arrive between the blocks. The coefficients $\alpha_0$ and $\alpha_1$ in \eqref{eq:rebalance-alpha} are the expected benchmark increments earned over the respective holding intervals. The retention parameter $\rho$ measures pressure carried from one block to the next and therefore depends on their separation. The liquidation deadline is part of the trading mandate and need not coincide with implementation $E$.

Trader $i$ privately observes its initial inventory
\begin{equation}\label{eq:types}
 \theta_i=x_{i,0},\qquad m_i=\E[\theta_i\mid\F_0].
\end{equation}
The joint prior is public and has finite second moments. Proposition~\ref{prop:one_date} permits arbitrary dependence across inventories. For two dates we assume independent priors with full support on $\R$, independent of the exogenous public information process. Gaussianity is unnecessary.

Let $\F_t$ contain public benchmark information, initial pressure, and outside orders through date $t$. Its law is unaffected by the investors' orders, including deviations. The public coefficient $\alpha_t$ is the conditional mean of the next increment of the benchmark component of price. Benchmark forecast innovations have conditional mean zero given the public information, all private types, and submitted orders, so private holdings convey no additional information about that increment. At each block, traders observe the current pressure $y_t$ and all earlier individual orders. Current orders are submitted simultaneously and then observed exactly. Trader $i$'s information is
\begin{equation}\label{eq:information}
 \mathcal I_{i,t}
 =\sigma\!\left(\F_t,\theta_i,(u_{j,r})_{j\le N,r<t},(y_r)_{r\le t}\right).
\end{equation}
Its own inventory follows from its initial holding and past orders. A rival's inventory must initially be inferred from the prior and subsequently from observed actions.

\subsection{Execution and liquidation costs}
For impact $\lambda>0$, retention $\rho\in[0,1]$, and publicly observed outside order $v_t^C$, inventories and pressure satisfy
\begin{align}
 x_{i,t+1}&=x_{i,t}+u_{i,t},\nonumber\\*
 y_{t+1}&=\rho\left[y_t+\lambda\left(\sum_j u_{j,t}+v_t^C\right)\right]
              +\xi^y_{t+1}.\label{eq:dynamics}
\end{align}
Pressure excludes the benchmark price component. The stage cost is
\begin{align}\label{eq:stage}
 L_{i,t}={}&\frac{\eta_{i,t}}2u_{i,t}^2+u_{i,t}y_t
       +\frac\lambda2u_{i,t}\left(\sum_j u_{j,t}+v_t^C\right)\nonumber\\
 &+\frac{\phi_{i,t}}2(x_{i,t}+u_{i,t})^2
       -\alpha_t(x_{i,t}+u_{i,t}),
\end{align}
where the cost coefficients $\eta_{i,t}>0$ and $\phi_{i,t}\ge0$ are deterministic. The execution terms charge for temporary cost, existing pressure, and the average displacement during the block. The remaining terms penalize post-trade inventory and credit its expected benchmark return. At $T$, the compulsory order is $-x_{i,T}$ and there is no outside order. For deterministic $\eta_i^L\ge0$, its cost is
\begin{equation}\label{eq:terminal}
 G_i=-x_{i,T}y_T+\frac\lambda2x_{i,T}\sum_jx_{j,T}
                      +\frac{\eta_i^L}{2}x_{i,T}^2.
\end{equation}
Each trader minimizes the expected sum of these costs conditional on its information.

Our two-date results set outside orders and pressure innovations to zero. Expected index demand enters through the benchmark increments in \eqref{eq:rebalance-alpha}. This convention credits the price displacement once over each holding interval and keeps benchmark demand distinct from the arbitrageurs' execution pressure.

Strategies are measurable with respect to \eqref{eq:information}. Admissible deviations may be nonlinear, type dependent, or privately randomized, provided their induced orders have finite second moments. Public inputs also have finite second moments. Conditional statements are made at histories with finite conditional second moments, and public signal spaces are standard Borel spaces. A Bayesian Nash equilibrium is optimal conditional on the initial type. For two dates, the belief system must satisfy Bayes' rule on the equilibrium path and continuation choices must be optimal at every private history.

\subsection{Inventory inference and quantity scale}
Write $a_i=u_{i,0}$ for the initial order. Exact observation makes the separating benchmark fully revealing after one round. With two traders, an exact aggregate and a trader's own order also identify the rival's order. When $\rho>0$, noiseless pressure $y_1=\rho\lambda(a_1+a_2)$ supplies that aggregate. Noise in a report alone would therefore be insufficient. Section~\ref{sec:noisy-execution} instead perturbs executed quantities after intended orders are chosen. Exact observation then reveals only the executed order, and continuation uses each trader's distinct private information.

Closing prices supply return-risk information but do not fix the quantity scale of this game. For any $a_{\rm qty}>0$, multiply inventories, orders, outside orders, and inventory-prior scales by $a_{\rm qty}$, and divide $(\lambda,\eta,\phi,\eta^L)$ by $a_{\rm qty}$. Pressure and execution-price displacements are unchanged, while every cost is multiplied by $a_{\rm qty}$. The transformed game therefore preserves incentives and the price law. \suppsection~\ref{app:identification} proves this equivalence and states which external quantity or cost restrictions can break it. Cost-to-impact ratios are invariant to this change of units. In the symmetric two-date game, the final running penalty and terminal coefficient both act on the same inventory. Write $L=\eta_i^L$ for the common liquidation coefficient and $v=L+\phi_1$. There are only four independent combinations, $\eta_0/\lambda$, $\eta_1/\lambda$, $\phi_0/\lambda$, and $v/\lambda$. The two components of $v$ cannot be distinguished within this timing structure.

\begin{table}[htbp]
\centering\small
\caption{Principal variables and their domains. \suppsection~\ref{app:notation} records the additional coefficients and conventions.}\label{tab:notation}
\begin{tabularx}{\textwidth}{@{}lXl@{}}
\toprule
Symbol & Meaning & Domain\\
\midrule
$D_t,p_t$ & Buffered log-capitalization gap and inclusion probability & $\R,[0,1]$\\
$R,A,E$ & Reference, announcement, and implementation dates & Calendar dates\\
$q_r$ & Benchmark displacement over holding interval $r$ & $\R$\\
$\bar\alpha_1$ & $\E[\alpha_1\mid\F_0]$, the maintained later conditional mean & $\R$\\
$\theta_i,m_i,x_{i,t}$ & Initial inventory, its public mean, current inventory & $\R$\\
$u_{i,t},v_t^C$ & Strategic and outside orders & $\R$\\
$y_t,\alpha_t$ & Price pressure and expected benchmark increment & $\R$\\
$\lambda,\rho$ & Impact per quantity unit and pressure retention & $(0,\infty),[0,1]$\\
$\eta_{i,t},\phi_{i,t},\eta_i^L$ & Temporary, holding, and liquidation coefficients & $\eta_{i,t}>0$, $\phi_{i,t},\eta_i^L\geq0$\\
$c_i,s$ & Mean first order and separating inventory slope & $\R,\R\setminus\{0\}$\\
$h,H_s$ & Last-date and candidate first-date curvature & $h>0$, $H_s\in\R$\\
$B,M$ & Initial-correction cap and production simulation budget & $(0,\infty)$\\
$\delta_0,\delta_1,\omega$ & Current, later, and conditional-law errors & $\R$\\
\bottomrule
\end{tabularx}
\end{table}
A verified candidate requires $H_s\geq0$. Formulas dividing by $H_s$ require $H_s>0$. The noisy extension writes this curvature as $H$.

%% file: sections/market_cap_prior.tex
\subsection{Market capitalization and review probabilities}\label{sec:capitalization-prior}
Let $R$, $A$, and $E$ denote the reference, announcement, and implementation dates of an index review. Before the reference date, the inclusion prior starts from a candidate's capitalization $F_t$ and a comparison capitalization $K_t$. Both use the same currency and a consistent share-count convention. The capitalization measure must match the selection rule. MSCI uses full company capitalization for size-segment ranking, with float-adjusted capitalization entering coverage, investability, and index weights~\cite{msci2026gimi}. We first hold the comparison identity, eligibility conditions, and buffer $b_{\rm cut}$ fixed. The local crossing event and relative variance are
\begin{equation}\label{eq:cap-gap}
 D_t=\log(F_t/K_t)-b_{\rm cut},\qquad
 I=\1_{\{D_R\geq0\}},\qquad
 \sigma_D^2=\sigma_F^2+\sigma_K^2-2\rho_{FK}\sigma_F\sigma_K.
\end{equation}
Here $\rho_{FK}$ is capitalization-return correlation, distinct from impact retention $\rho$. Under the physical law $dD_t=\mu_D\,dt+\sigma_D\,dW_t$, with $\sigma_D>0$ and $W$ a Brownian motion relative to the public filtration $\F_t$, the probability is
\begin{equation}\label{eq:cap-prior}
 p_t=\Pr(I=1\mid\F_t)
 =\Phi\!\left(\frac{D_t+\mu_D\tau_R}{\sigma_D\sqrt{\tau_R}}\right),
 \qquad \tau_R=R-t>0.
\end{equation}
Time is measured in years. The baseline sets the relative log drift $\mu_D$ to zero. With geometric capitalization processes, $\mu_D=\mu_F-\mu_K-(\sigma_F^2-\sigma_K^2)/2$, so zero log drift need not mean equal arithmetic returns. Equation~\eqref{eq:cap-prior} is a physical event probability. An option delta $\Phi(d_1)$ is a different quantity~\cite{blackscholes1973,margrabe1978}.

The local horizon ends at $R$. If the reference inputs and rule are observed, $p_R=I$. The announcement at $A$ publishes the provider's decision, and implementation at $E$ generates the associated index trades. MSCI specifies a price-cutoff window and additional selection criteria~\cite{msci2026gimi}. For a random reference date, the coherent extension is
\begin{equation}\label{eq:reference-mixture}
 p_t=\sum_{r}\Pr(R=r\mid\F_t)
                   \Pr(D_r\geq0\mid\F_t,R=r).
\end{equation}
Observed past gaps determine the terms for elapsed reference dates. If $R$ is independent of the capitalization process, future-date terms use \eqref{eq:cap-prior}. A changing rank cutoff or uncertain eligibility instead requires a joint selection calculation. The equilibrium results below require the resulting probability to be the conditional expectation of a fixed review event, not a particular normal formula.

Strategic orders affect execution pressure but do not alter the capitalization inputs or the provider's selection rule. Private inventory types are independent of this exogenous public process. The market-cap prior describes a common review outcome, while the inventory priors describe different private holdings.

To translate inclusion into the trading opportunity, let $\mathfrak d\in\R$ be a deterministic price-displacement amplitude and let $\zeta_t^{\rm ev}$ be a deterministic event profile. The public benchmark component is $S_t^{\rm bmk}=\mathfrak d\zeta_t^{\rm ev} p_t$. At execution blocks $t_0<t_1<t_2$, write $p_r=p_{t_r}$ and $q_r=\mathfrak d(\zeta_{t_{r+1}}^{\rm ev}-\zeta_{t_r}^{\rm ev})$, and index public information by block. Since $p_t=\E[I\mid\F_t]$ is a martingale,
\begin{equation}\label{eq:rebalance-alpha}
 \alpha_r=\E[S_{t_{r+1}}^{\rm bmk}-S_{t_r}^{\rm bmk}\mid\F_{t_r}]=q_rp_r,
 \qquad \bar\alpha_1=q_1p_0.
\end{equation}
This construction credits the benchmark change over each holding interval. The same price effect is not also charged through outside orders. If the review outcome is revealed before the second block, $\alpha_1=q_1I$. After announcement, a comparison conditional on the published review uses the realized outcome and is unaffected by the earlier inclusion probability.

%% file: sections/equilibrium.tex
\section{Private inventories and equilibrium}\label{sec:equilibrium}
\subsection{One discretionary date}
With one execution block before the prescribed unwind, each arbitrageur adjusts its private rebalance position using the public return forecast. Set $T=1$, suppress date subscripts on cost coefficients, and write $y,v^C,\alpha_0$ for the public inputs. The conditional mean of any terminal pressure innovation is zero given public information, types, and submitted orders. Define
\begin{align}\label{eq:one_coefficients}
 c&=\lambda(1-\rho),&h_i&=\eta_i+\phi_i+\eta_i^L+2c,\nonumber\\
 d_i&=\phi_i+\eta_i^L+c,&e&=(1-\rho)y+\lambda(1/2-\rho)v^C-\alpha_0.
\end{align}
With dependent initial positions, an arbitrageur's own holding can inform its assessment of rival holdings. The conditional expectations below retain this information.
\Needspace{10\baselineskip}
\begin{proposition}[One-date equilibrium]\label{prop:one_date}\label{prop:correlated_static}
For any finite number of traders and any joint square-integrable inventory prior, the game has a unique Bayesian Nash equilibrium in square-integrable strategies, up to almost-sure equality. It solves
\begin{equation}\label{eq:correlated_static}
 h_i u_i+c\sum_{j\ne i}\E[u_j\mid\F_0,\theta_i]
 =-d_i\theta_i-\frac\lambda2\sum_{j\ne i}\E[\theta_j\mid\F_0,\theta_i]-e.
\end{equation}
The solution need not be affine. Independent private randomization does not enlarge the equilibrium set.
\end{proposition}
The conditional cost is strictly convex in the trader's own order. The joint first-order operator is self-adjoint, with quadratic form
\begin{equation}\label{eq:static_coercive}
 \sum_i(h_i-c)\E[u_i^2]+c\E\left[\left(\sum_i u_i\right)^2\right]
 \geq\min_i(h_i-c)\sum_i\E[u_i^2]>0
\end{equation}
for a nonzero strategy vector. This coercivity gives existence and uniqueness in the product of the traders' $L^2$ spaces. \suppsection~\ref{app:bayes-one} gives the proof and a Gaussian correlated-type formula.

Under conditional independence, let $m_i=\E[\theta_i\mid\F_0]$. The solution reduces to
\begin{align}
 u_i^*&=\mu_i-\frac{d_i}{h_i}(\theta_i-m_i),\label{eq:one_policy}\\
 h_i\mu_i+c\sum_{j\ne i}\mu_j
 &=-d_i m_i-\frac\lambda2\sum_{j\ne i}m_j-e.\label{eq:one_means}
\end{align}
An additional unit of private inventory reduces the order by $d_i/h_i$. With identical costs, a common change $\Delta\alpha_0$ in the expected rebalance return shifts every mean order by $\Delta\alpha_0/[h+(N-1)c]$. Thus each arbitrageur responds to its own prepositioned holding and to the public forecast through different coefficients.

\input{sections/region_results}

%% file: sections/region_results.tex
\subsection{Two dates with symmetric cost coefficients}\label{sec:region-family}
Two arbitrageurs trade in two discretionary blocks before the prescribed unwind. Initial pressure, outside orders, and pressure innovations are zero. Both have temporary coefficients $\eta_0,\eta_1>0$, inventory penalties $\phi_0,\phi_1\geq0$, and terminal coefficient $L\geq0$. Impact is $\lambda>0$ and retention is $\rho\in[0,1]$. The initial inventories are independent, have finite second moments, and have full support on $\R$. They are independent of the exogenous public information. The public forecasts have finite second moments, and $\bar\alpha_1=\E[\alpha_1\mid\F_0]$. Gaussian priors are not required.

For a nonzero common slope $s$, consider candidate first orders and public inferences
\begin{equation}\label{region:separation}
 a_i^*=c_i+s(\theta_i-m_i),\qquad
 \widehat\theta_i=m_i+\frac{a_i-c_i}{s},\qquad
 \widehat x_i=\widehat\theta_i+a_i.
\end{equation}
The offsets $c_i$ are mean orders. Define
\begin{align}\label{region:last-coefficients}
 b&=1-\rho,& c&=\lambda b,&
 h&=\eta_1+\phi_1+L+2c,&d&=\phi_1+L+c,\nonumber\\
 k&=-\frac{hd-c\lambda/2}{h^2-c^2},&
 \ell&=-\frac{h\lambda/2-cd}{h^2-c^2},&
 g&=-\frac b{h+c},&\beta&=\frac1{h+c}.
\end{align}
Here $h-c>0$ and $h+c>0$. At date 1, put $Y=\rho\lambda(a_1+a_2)$ and set
\begin{equation}\label{region:continuation}
 w_i=k\widehat x_i+\ell\widehat x_j+gY+\beta\alpha_1,
 \qquad
 u_{i,1}^*=w_i-\frac dh(\theta_i+a_i-\widehat x_i).
\end{equation}
After an arbitrageur deviates, its own continuation uses the actual holding, while the rival uses the holding inferred from the observed order. The final term in \eqref{region:continuation} accounts for this difference.

An increase in trader $i$'s first order changes the rival's last order at rate $r_s$. After optimizing its own continuation, trader $i$ faces first-date curvature $H_s$ and own-type coefficient $A_s$, where
\begin{align}\label{region:profile-coefficients}
 r_s&=\ell(1+1/s)+g\rho\lambda,&
 f_s&=\lambda(1/2-\rho)r_s-\lambda\rho^2,\nonumber\\
 \tau_s&=\frac{d+c(r_s+\rho)}h,& Q_0&=\phi_0+\phi_1+L+\lambda,\nonumber\\
 A_s&=Q_0+f_s-\tau_s d,&
 H_s&=\eta_0+\lambda+Q_0+2f_s-h\tau_s^2.
\end{align}
The term $\ell/s$ in $r_s$ is the response to the inferred initial inventory. The mean-order system and its auxiliary coefficients are given in \suppsection~\ref{app:region-verification}. Its eigenvalues are $M_+$ and $M_-$. These coefficients depend on the selected slope.

\begin{proposition}[Verification for symmetric costs]\label{prop:region-verification}
Suppose $s\ne0$ satisfies
\begin{equation}\label{region:verification-conditions}
 \Psi(s,\rho):=sH_s+A_s=0,\qquad H_s\geq0,\qquad M_+M_-\ne0.
\end{equation}
Solve \eqref{region:means} for $c_1,c_2$. The orders \eqref{region:separation} and \eqref{region:continuation}, with point-mass public beliefs at the inferred types, form a perfect Bayesian equilibrium. At a private history, a trader retains its actual type and uses the inferred rival type. Against any admissible unilateral strategy with first order $a$ and last order $u$, the excess conditional expected cost is
\begin{equation}\label{region:verification-gap}
 \frac{H_s}{2}(a-a_i^*)^2
 +\frac h2\E\!\left[(u-u_i^{\rm br})^2\mid\F_0,\theta_i\right],
\end{equation}
where $u_i^{\rm br}$ is the optimal continuation after $a$. If the first order is randomized, its squared difference is also averaged. When $H_s>0$, both choices are strict best responses, up to almost-sure equality. When $H_s=0$, every admissible first order followed by its optimal continuation has the same cost against the prescribed rival. A root with $H_s<0$ cannot verify an equilibrium under unrestricted orders.
\end{proposition}

\input{sections/prior_invariance}

The game depends on $L$ and $\phi_1$ only through $v=L+\phi_1$. After division by $\lambda$, its four independent cost coordinates are $\eta_0/\lambda$, $\eta_1/\lambda$, $\phi_0/\lambda$, and $v/\lambda$.

\subsection{A retention boundary for forecast sensitivity}\label{sec:region-boundary}
Set
\begin{equation}\label{region:normalization}
 \lambda=\eta_0=\eta_1=1,\qquad L=2,\qquad \phi_0=\phi_1=0.
\end{equation}
For $s\ne0$, the slope condition is
\begin{equation}\label{region:cleared-equation}
 \Psi(s,\rho)=
 \frac{\mathcal P(s,\rho)}{36s(\rho-4)^2(\rho-2)^2},\qquad
 \mathcal P(s,\rho)=a_2(\rho)s^2+a_1(\rho)s+a_0(\rho).
\end{equation}
\suppsection~\ref{app:region-signs} gives the coefficient polynomials and exact sign certificates. Throughout $[0,1]$, $a_2>0$ and the discriminant is positive. Write
\begin{equation}\label{region:branches}
 s_{\rm st}(\rho)=\frac{-a_1-\sqrt{a_1^2-4a_2a_0}}{2a_2},\qquad
 s_{\rm sh}(\rho)=\frac{-a_1+\sqrt{a_1^2-4a_2a_0}}{2a_2}.
\end{equation}
The first root is the steep branch and is negative throughout the interval.

\begin{theorem}[Classification within the separating family]\label{thm:region-classification}
Under \eqref{region:normalization}, let
\begin{equation}\label{region:critical-values}
 \rho_0=\frac{3-\sqrt7}{2},\qquad
 \rho_c=2-\sqrt2,\qquad
 s_c=\frac{163-116\sqrt2}{49}.
\end{equation}
The steep branch satisfies $H_s>0$ and $M_\pm>0$ for every $\rho\in[0,1]$. It therefore gives a separating equilibrium throughout that interval. The shallow branch has the following properties.
\begin{enumerate}
\item For $0\leq\rho<\rho_c$, $\rho\ne\rho_0$, it has $H_s<0$ and does not give an equilibrium. At $\rho_0$ the polynomial root is zero and is excluded from the separating construction.
\item At $\rho_c$, it has $s=s_c$, $A_s=H_s=0$, and
\begin{equation}\label{region:critical-means}
 M_+=\frac{35\sqrt2-8}{24}>0,
 \qquad M_-=\frac{14-3\sqrt2}{8}>0.
\end{equation}
It gives a non-strict perfect Bayesian equilibrium.
\item For $\rho_c<\rho\leq1$, it has $H_s>0$ and $M_\pm>0$, and gives a second separating equilibrium.
\end{enumerate}
These are all slopes that satisfy the verification conditions within profiles \eqref{region:separation} with the stated inverse beliefs and continuation. The theorem does not classify equilibria outside this family.
\end{theorem}

Along the shallow branch, the loss of curvature is transverse. In particular,
\begin{equation}\label{region:curvature-asymptotic}
 H_{s_{\rm sh}(\rho)}
 =\kappa(\rho-\rho_c)+O((\rho-\rho_c)^2),\qquad
 \kappa=\frac{856+704\sqrt2}{577}>0.
\end{equation}
To assess an inaccurate rebalance forecast, let one arbitrageur correct only the current benchmark increment, by $\delta_0$, while the rival retains its strategy and inverse rule. For $\rho>\rho_c$ sufficiently close to the boundary, the optimal correction to the first order and its cost reduction are
\begin{equation}\label{region:current-error}
 \Delta a_i=\frac{\delta_0}{H_s},\qquad
 \Reg_i=\frac{\delta_0^2}{2H_s}
 \sim\frac{\delta_0^2}{2\kappa(\rho-\rho_c)}.
\end{equation}
Thus there is no uniform quadratic forecast-loss bound over this branch without a positive curvature margin. At the boundary, any nonzero current-forecast correction leaves an affine profiled objective against the retained rival rule. Its infimum is $-\infty$, and fixed-rule regret is infinite when orders are unrestricted.

If both arbitrageurs instead recalculate their equilibrium orders using a changed $\alpha_0$, each mean changes at rate $1/M_+$. This rate remains finite at \eqref{region:critical-means}. The large unilateral response therefore coexists with a regular adjustment when both arbitrageurs recalculate together.

The role of inventory inference is visible in the derivative of the rival's response. Remove $\ell/s$ from $r_s$ at $(s_c,\rho_c)$, hold the primitive costs and retention fixed, and recompute $f_s$ and $\tau_s$. The resulting profiled curvature is
\begin{equation}\label{region:physical-diagnostic}
 H_{\rm physical}=\frac{179}{144}+\frac{67\sqrt2}{72}>0.
\end{equation}
This calculation compares derivatives within the stated assessment while holding the remaining response fixed.

\subsection{Persistence under changes in economic costs}\label{sec:region-persistence}
Let $\mathbf q=(\eta_0/\lambda,\eta_1/\lambda,\phi_0/\lambda,v/\lambda)$ and $\mathbf q^0=(1,1,0,2)$. Use the normalized costs $\lambda=1$ when differentiating in $\mathbf q$.

\begin{theorem}[A nearby critical surface]\label{thm:region-persistence}
There is a neighborhood of $\mathbf q^0$ and smooth functions $\rho_c(\mathbf q)$ and $s_c(\mathbf q)$ such that
\[
 \Psi(s_c(\mathbf q),\rho_c(\mathbf q);\mathbf q)=0,
 \qquad H_{s_c(\mathbf q)}(\rho_c(\mathbf q);\mathbf q)=0.
\]
On its economically admissible part, $\rho_c(\mathbf q)\in(0,1)$, $s_c(\mathbf q)\ne0$, and both mean eigenvalues are positive. The local stationary branch through this pair has curvature
\begin{equation}\label{region:perturbed-asymptotic}
 H_s=\lambda\kappa(\mathbf q)(\rho-\rho_c(\mathbf q))
       +O((\rho-\rho_c(\mathbf q))^2),\qquad \kappa(\mathbf q)>0.
\end{equation}
It gives strict equilibria on the side $\rho>\rho_c(\mathbf q)$, a non-strict equilibrium on the surface, and negative-curvature stationary profiles on the other side. The nearby steep equilibrium also persists and retains positive curvature.
At $\mathbf q^0$ the boundary derivatives are
\begin{equation}\label{region:surface-derivatives}
 \nabla_{\mathbf q}\rho_c
 =\left(\frac38-\frac{\sqrt2}{2},\ 
         \frac58-\frac{\sqrt2}{4},\ \frac58,\ 0\right).
\end{equation}
\end{theorem}

In particular, set $\phi_0/\lambda=\phi_1/\lambda=\varepsilon>0$ and retain the other reference ratios. For all sufficiently small $\varepsilon$,
$\rho_c(\mathbf q)=2-\sqrt2+5\varepsilon/8+O(\varepsilon^2)$.
Thus a small charge for carrying rebalance inventory at each block shifts the boundary without eliminating it. The recomputed game has strictly positive inventory penalties and arbitrarily large unilateral forecast-loss loading near the shifted boundary.

\input{sections/cost_mechanism}

\subsection{Vanishing inventory uncertainty}\label{sec:region-variance}
Under a separating strategy, exact order observation identifies arbitrarily small differences in initial holdings. At $\rho=1$, take $m_i=0$, $\alpha_0=1$, $\alpha_1=0$, and types $\theta_i=\varepsilon Z_i$, where the $Z_i$ are independent, centered, square-integrable variables with full support. For every $\varepsilon>0$, the two separating equilibria have mean first orders
\begin{equation}\label{region:variance-limit}
 c_{\rm st}=\frac34-\frac{\sqrt{33}}{44},\qquad
 c_{\rm sh}=\frac34+\frac{\sqrt{33}}{44}.
\end{equation}
Their orders converge in $L^2$ to these constants as $\varepsilon\downarrow0$. If instead the initial inventories are common knowledge to be zero, the unique full-information first order is $6/11$ for each trader. Neither limit in \eqref{region:variance-limit} equals $6/11$. Thus the small-variance limit in this separating family differs from the full-information equilibrium.

A fixed-strategy signal calculation explains the distinction. With a Gaussian type of variance $\sigma^2$ and an observed order $c+s\theta+\nu Z$, where $Z$ is independent standard normal noise, the derivative of the posterior mean with respect to the observation is
\begin{equation}\label{region:noise-ratio}
 K(\sigma,\nu)=\frac{s\sigma^2}{s^2\sigma^2+\nu^2}.
\end{equation}
For fixed $s\ne0$, its iterated limits are $1/s$ when observation noise vanishes first and $0$ when type uncertainty vanishes first. Section~\ref{sec:noisy-execution} recomputes strategies and beliefs jointly for a Gaussian executed-order game.

%% file: sections/prior_invariance.tex
\subsection{How the inclusion prior changes orders}\label{subsec:prior-equilibrium}
\begin{proposition}[Public review probabilities]\label{prop:prior-closure}
Under the two-date assumptions, let $p_t=\E[I\mid\F_t]$ be independent of private inventories and use the benchmark increments in \eqref{eq:rebalance-alpha}. Fix the cost coefficients and a verified separating slope $s$. The prior changes the mean orders, but leaves $s$, the continuation slopes, $h$, $H_s$, $F_s$, and the mean-system eigenvalues unchanged. For two initial probabilities $p$ and $p'$ with the same inventory means and event profile,
\begin{equation}\label{eq:prior-mean-response}
 c_i(p')-c_i(p)=\frac{q_0-F_sq_1}{M_+}(p'-p),\qquad i=1,2.
\end{equation}
The statement also holds for a coherent mixture over reference dates or a joint rank-based review event.
\end{proposition}
The conditional-expectation identity in \eqref{eq:rebalance-alpha} and the mean equations prove the result. \suppsection~\ref{app:capitalization-prior} gives the details. Thus the market-cap prior determines expected rebalance demand without changing the verified curvature boundary. A common unresolved Bernoulli shock in both inventory types would violate their maintained independence.

%% file: sections/cost_mechanism.tex
\subsection{Inferential feedback and a balanced cost family}\label{sec:cost-mechanism}
An arbitrageur's initial order changes the rival's continuation through inventory inference and through its direct effects on holdings and price pressure. Put $v=L+\phi_1$, $r_p=\ell+g\rho\lambda$, $z=\ell/s$, and $\tau_p=\{d+c(r_p+\rho)\}/h$. Let $H_p$ denote the curvature expression in \eqref{region:profile-coefficients} evaluated at response $r_p$. Direct substitution gives
\begin{equation}\label{mechanism:curvature-decomposition}
 H_s=H_p+2\{\lambda(1/2-\rho)-c\tau_p\}z-\frac{c^2}{h}z^2.
\end{equation}
For $\rho>1/2$, $\tau_p\geq0$, and $z\geq0$, curvature decreases strictly as $z$ increases with the other terms fixed. The linear and quadratic terms record the effect of the inference derivative within the prescribed response. An alternative observation rule would require recomputing equilibrium strategies and beliefs.

The cost surface has a simple expression when the first temporary coefficient balances the later temporary coefficient and the first inventory penalty.
\begin{proposition}[A balanced local threshold]\label{prop:balanced-threshold}
In the neighborhood of Theorem~\ref{thm:region-persistence}, restrict costs to $\eta_0=\eta_1+\phi_0$. The critical pair has $\tau_s=1$ and
\begin{equation}\label{mechanism:balanced-threshold}
 \rho_c=1+\frac{\eta_0}{\lambda}
       -\sqrt{\left(\frac{\eta_0}{\lambda}\right)^2+\frac{\eta_1}{\lambda}}.
\end{equation}
Evaluate $\ell,g,h,d$ at this retention and recover
\begin{equation}\label{mechanism:balanced-slope}
 r_c=\frac{h-d}{\lambda(1-\rho_c)}-\rho_c,
 \qquad s_c=\frac{\ell}{r_c-\ell-g\rho_c\lambda}.
\end{equation}
These denominators and $s_c$ remain nonzero, and $M_\pm$ remain positive, after a sufficiently small admissible cost change from the reference pair.
\end{proposition}
\suppsection~\ref{app:cost-mechanism} gives a scalar critical equation and the proof. When $\phi_0=0$ and $\eta_0=\eta_1$, writing $r=\eta_1/\lambda$ gives $\rho_c=1+r-\sqrt{r(1+r)}$. This recovers $2-\sqrt2$ at $r=1$. Within this balanced local family, the threshold is exactly independent of $v$. Its response to a change in the first inventory penalty can still depend on that cost. At $\lambda=\eta_0=\eta_1=1$ and $\phi_0=0$, for $v$ near $2$, the transverse derivative is $\partial\rho_c/\partial\phi_0=(v+3)/8$, so its derivative with respect to $v$ is $1/8$.

%% file: sections/certificate.tex
\section{The cost of forecast error}\label{sec:bayes_certificate}
Correcting an approximate inclusion probability changes an arbitrageur's order. A rival then revises its inferred inventory, so the correction must be evaluated together with that response. We measure its gain while retaining the rivals' initial-order, inference, and continuation rules. Their future orders still respond to the history generated by a deviation. For a prescribed profile $\widetilde U$, define
\begin{equation}\label{cert:regret}
 \Reg_i(\widetilde U\mid\mathcal I_{i,0})
 =J_i(\widetilde U\mid\mathcal I_{i,0})
 -\inf_{u_i}J_i(u_i,\widetilde U_{-i}\mid\mathcal I_{i,0}).
\end{equation}
The infimum allows revision of all remaining orders. It holds the inventory prior, physical costs, and rivals' prescriptions fixed. It does not compare the costs of two jointly recalculated equilibria.

\subsection{Exact unilateral gains}
For one date, replace only $\alpha_0$ by $\widetilde\alpha_0$ when constructing the prescribed Bayesian equilibrium. Pressure, outside orders, and the joint inventory prior retain their maintained values. Put $\delta_0=\alpha_0-\widetilde\alpha_0$.
\begin{proposition}[One-date forecast loss]\label{cert:one_date}
Under Proposition~\ref{prop:one_date}, including correlated inventories, the best response and gain are
\begin{equation}\label{cert:gain_one}
 u_i^{\rm BR}=\widetilde u_i+\frac{\delta_0}{h_i},
 \qquad \Reg_i=\frac{\delta_0^2}{2h_i}.
\end{equation}
\end{proposition}
The maintained cost has derivative $-\delta_0$ at the prescribed order and curvature $h_i$. Completing the square proves the result. The position affects the order's level but drops out of this forecast correction.

For two dates, fix a verified separating assessment with $H_s>0$, using the general cost coefficients in \eqref{region:last-coefficients} and \eqref{region:profile-coefficients} and the mean coefficients in \suppsection~\ref{app:region-verification}. Construct $\widetilde U$ from approximate public coefficients $\widetilde\alpha_0,\widetilde\alpha_1$ and a chosen surrogate conditional mean $\widetilde{\bar\alpha}_1$. Solve \eqref{region:means} with these inputs. The resulting centers and the fixed slope specify the inverse rules retained after a deviation. Both $\alpha_t$ and $\widetilde\alpha_t$ are $\F_t$-measurable exogenous inputs whose law is unchanged by deviations. We require all these inputs, including $\widetilde{\bar\alpha}_1\in L^2(\F_0)$, to have finite second moments under the maintained law. Define
\begin{equation}\label{cert:errors}
 \delta_t=\alpha_t-\widetilde\alpha_t,\quad t=0,1,
 \qquad \omega=\E[\widetilde\alpha_1\mid\F_0]-\widetilde{\bar\alpha}_1.
\end{equation}
The conditional-mean error $\omega$ can come from numerical integration or an approximate public transition law. It is distinct from an error in a realized coefficient. The approximate inputs are shared public quantities, so both traders observe the prescribed centers and inverse maps. An unobserved trader-specific computational error would mix inventory information with private numerical noise and generally invalidate exact inversion. That would require a different information model. The present comparison measures the exploitability of a public approximate profile under the maintained game.

\begin{theorem}[Two-date forecast loss]\label{cert:two_date}
For a verified assessment with $H_s>0$, put
\begin{equation}\label{cert:e0}
 e_0=-\delta_0+(\tau_s-1)\E[\delta_1\mid\F_0]+F_s\omega.
\end{equation}
The best response submits $a_i^{\rm BR}=\widetilde a_i-e_0/H_s$. At every resulting date-1 history it submits $\widetilde u_{i,1}+\delta_1/h$, with the prescribed continuation evaluated at that history and at the trader's actual inventory. The gain over all admissible unilateral strategies is
\begin{equation}\label{cert:gain_two}
 \boxed{\displaystyle
 \Reg_i(\widetilde U\mid\mathcal I_{i,0})
 =\frac{e_0^2}{2H_s}
 +\frac{\E[\delta_1^2\mid\F_0]}{2h}.}
\end{equation}
\end{theorem}
The last-date correction is a square completion with curvature $h$. After that optimization, the first-date objective has derivative $e_0$ at the prescribed order and curvature $H_s$. \suppsection~\ref{app:certificate} derives both from the original trading costs. The derivative includes $\ell/s$, so a rival's inference changes with the first-order deviation. The type-independent gain uses the fixed affine assessment and exogenous public information. It is not a general consequence of private inventories.

\subsection{Error directions and a uniform margin}
Correlated errors must be combined before squaring. If components $f$ contribute residuals $e_0^f$ and later errors $\delta_1^f$, then
\begin{equation}\label{cert:gram}
 G_{fg}=\frac{e_0^fe_0^g}{2H_s}
 +\frac{\E[\delta_1^f\delta_1^g\mid\F_0]}{2h},
 \qquad \Reg_i=\sum_{f,g}G_{fg}.
\end{equation}
This Gram matrix is positive semidefinite, although individual cross terms may be negative. With errors deterministic at date 0 and $\omega=0$, the loss is $\frac12\delta^{\mathsf T}\mathcal W_s\delta$, where
\begin{equation}\label{cert:two_error_matrix}
 \mathcal W_s=\begin{pmatrix}
 H_s^{-1}&(1-\tau_s)H_s^{-1}\\
 (1-\tau_s)H_s^{-1}&(1-\tau_s)^2H_s^{-1}+h^{-1}
 \end{pmatrix}.
\end{equation}
Its determinant is $1/(H_sh)>0$. Canceling the first-date residual cannot remove a nonzero later forecast loss.

A uniform guarantee must state a parameter region with curvature bounded away from zero. Let $\mathcal P$ collect maintained costs and selected assessments satisfying
\[
 \inf_{\mathcal P}H_s\geq\gamma_0>0,\qquad
 \inf_{\mathcal P}h\geq\gamma_1>0,\qquad
 \sup_{\mathcal P}|\tau_s-1|\leq K_\tau,\qquad
 \sup_{\mathcal P}|F_s|\leq K_F.
\]
If $|\delta_t|\leq\varepsilon_t$ and $|\omega|\leq\varepsilon_m$, then
\begin{equation}\label{cert:uniform}
 \sup_{\mathcal P}\Reg_i
 \leq\frac{(\varepsilon_0+K_\tau\varepsilon_1+K_F\varepsilon_m)^2}{2\gamma_0}
       +\frac{\varepsilon_1^2}{2\gamma_1}.
\end{equation}
Theorem~\ref{thm:region-classification} rules out a uniform bound as the positive-curvature shallow branch approaches the boundary. Small positive inventory penalties do not restore it, by Theorem~\ref{thm:region-persistence}. \suppsection~\ref{app:accuracy} gives a finite-simulation probability guarantee. We next consider what can be guaranteed without a positive curvature margin when the correction itself is limited.

\input{sections/bounded_results}

\input{sections/capitalization_error}

%% file: sections/bounded_results.tex
\subsection{Finite corrections and sampling effort}\label{sec:bounded_correction}
For an arbitrageur revising a rebalance position, fix $B>0$ and restrict only the initial correction $\Delta=a_i-\widetilde a_i$ to $[-B,B]$. The last order can still be optimized, and rivals retain their prescribed inference and continuation rules. We include verified assessments with $H_s=0$ and $M_+M_-\ne0$. The prescribed mean orders still solve the same system without division by $H_s$, and the residual calculation remains valid. For $H\geq0$, define
\begin{equation}\label{eq:bounded_gain}
 G_B(e,H)=\max_{|\Delta|\leq B}\{-e\Delta-H\Delta^2/2\}.
\end{equation}
For $H>0$, the maximizing correction is
$-\operatorname{sgn}(e)\min\{|e|/H,B\}$. At $H=0$, $G_B(e,0)=B|e|$.

\begin{proposition}[Sharp gain under a finite correction limit]\label{prop:bounded_gain}
For $H_s\geq0$, the maximum unilateral gain with this restriction is
\begin{equation}\label{eq:bounded_regret}
 \Reg_i^B=G_B(e_0,H_s)+\frac{\E[\delta_1^2\mid\F_0]}{2h}
 \leq B|e_0|+\frac{\E[\delta_1^2\mid\F_0]}{2h}.
\end{equation}
For a current error $\delta$ alone, with $\delta_1=\omega=0$, let $\mathcal H$ be the positive curvatures in any verified shallow-branch neighborhood approaching the critical point. Then
\begin{equation}\label{bounded:sharp}
 \sup_{H\in\mathcal H}G_B(-\delta,H)=B|\delta|.
\end{equation}
Consequently, no finite $C$ bounds this gain by $C\delta^2$ uniformly over that neighborhood for all sufficiently small nonzero errors.
\end{proposition}
The supremum need not be attained among strict assessments. For each fixed $H>0$, the gain is quadratic when $|\delta|\leq HB$. The sharp bound over the near-critical family is linear. Only the deviating arbitrageur faces the correction limit, and rivals retain their prescribed rules. An equilibrium in which all arbitrageurs face new order limits is outside this comparison.

\begin{corollary}[Pointwise and uniform sampling rates]\label{bounded:sampling}
Fix $p\in(0,1)$, $q\ne0$, and $B>0$. Let the current error be
$\delta_n=q(p-\widehat p_n)$, where $n\widehat p_n\sim\operatorname{Bin}(n,p)$ is an exogenous public production estimate independent of inventories. Set $\delta_0=\delta_n$ and $\delta_1=\omega=0$. At each fixed $H>0$,
\begin{equation}\label{bounded:pointwise-rate}
 \E G_B(-\delta_n,H)\sim\frac{q^2p(1-p)}{2Hn}.
\end{equation}
Over the same near-critical family,
\begin{align}
 \sup_{H\in\mathcal H}\E G_B(-\delta_n,H)
 &=B|q|\E|p-\widehat p_n|
 \leq B|q|\sqrt{\frac{p(1-p)}n},\label{bounded:uniform-rate}\\
 \sup_{H\in\mathcal H}\E G_B(-\delta_n,H)
 &\sim B|q|\sqrt{\frac{2p(1-p)}{\pi n}}.\label{bounded:uniform-asymptotic}
\end{align}
\end{corollary}
For a given tolerance on expected gain, the required draw count grows as the inverse tolerance at fixed curvature and as the inverse squared tolerance uniformly over the branch. A useful crossover scale is
$n\asymp q^2p(1-p)/(H^2B^2)$, where a typical error becomes comparable to $HB$. This is a scale comparison, not a finite-sample confidence threshold.

The uniform objective also changes the allocation rule. For finitely many public states, set
$\mathfrak a_j=\pi_j B_j|q_j|\sqrt{p_j(1-p_j)}>0$.
The bound on the weighted expected gain is $\sum_j\mathfrak a_j/\sqrt{n_j}$. With known probabilities, unit draw costs, and continuous production budget $M$, its unique minimizer is
\begin{equation}\label{bounded:allocation}
 n_j^*=\frac{M\mathfrak a_j^{2/3}}{\sum_k\mathfrak a_k^{2/3}},
 \qquad
 \min_{\sum_jn_j=M}\sum_j\frac{\mathfrak a_j}{\sqrt{n_j}}
 =\frac{(\sum_j\mathfrak a_j^{2/3})^{3/2}}{\sqrt M}.
\end{equation}
It also minimizes the leading interior-probability asymptotic loss, which has the common factor $\sqrt{2/\pi}$. It need not minimize the exact finite-binomial loss. \suppsection~\ref{bounded:proofs} proves the results and compares integer allocations. When probabilities must be estimated, the pilot and its cost enter the allocation, as in the fixed-assessment experiments below.

\begin{figure}[htbp]
 \centering
 \includegraphics[width=\textwidth]{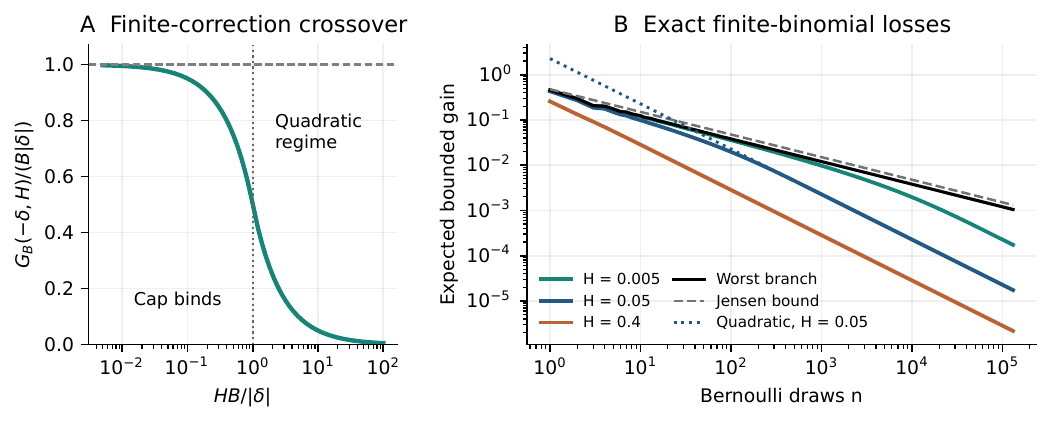}
 \caption{Finite corrections change the uniform sampling rate. Panel A gives the exact crossover for a fixed nonzero current error. Panel B evaluates finite binomial sums with $B=|q|=1$ and $p=0.35$. The worst-branch curve is the exact supremum over positive curvatures approaching zero. Dashed gray gives the Jensen envelope. The dotted blue curve is the fixed-curvature quadratic approximation at $H=0.05$. All inputs are constructed.}
 \label{fig:bounded-sampling}
\end{figure}

%% file: sections/capitalization_error.tex
\subsection{The cost of a capitalization-prior error}\label{subsec:cap-error}
Suppose the review is revealed before the second block. The maintained coefficients are $\alpha_0=q_0p$ and $\alpha_1=q_1I$. A stored approximation $\widehat p$ supplies $\widetilde\alpha_0=q_0\widehat p$ and $\widetilde{\bar\alpha}_1=q_1\widehat p$, while the second coefficient uses the observed outcome. Substitution into Theorem~\ref{cert:two_date} gives
\begin{equation}\label{eq:cap-probability-loss}
 e_0=\chi_s(p-\widehat p),\qquad
 \chi_s=F_sq_1-q_0,\qquad
 \Reg_i=\Lambda_s(p-\widehat p)^2,\qquad
 \Lambda_s=\frac{\chi_s^2}{2H_s}.
\end{equation}
The probability error enters the current forecast and the conditional mean together. These effects can cancel when $\chi_s=0$.

\begin{corollary}[Capitalization-gap error]\label{cor:cap-error}
Fix $\tau_R>0$, $\sigma_D>0$, and a verified assessment with $H_s>0$. Let $p(D)$ be \eqref{eq:cap-prior} and use $\widehat p=p(D+e)$, with $|e|\leq\varepsilon$. Define
\begin{equation}\label{eq:cap-error-modulus}
 m_\varepsilon
 =2\Phi\!\left(\frac{\varepsilon}{2\sigma_D\sqrt{\tau_R}}\right)-1.
\end{equation}
Then the sharp bounds over capitalization gaps and allowed errors are
\begin{equation}\label{eq:cap-error-gain}
 \sup_{D,\,|e|\leq\varepsilon}\Reg_i=\Lambda_s m_\varepsilon^2,
 \qquad
 \sup_{D,\,|e|\leq\varepsilon}\Reg_i^B
       =G_B(\chi_s m_\varepsilon,H_s).
\end{equation}
For a fixed gap and $e\to0$,
\begin{equation}\label{eq:cap-loss-local}
 \Reg_i=\Lambda_s\frac{\varphi(z)^2}{\sigma_D^2\tau_R}e^2+o(e^2),
 \qquad z=\frac{D+\mu_D\tau_R}{\sigma_D\sqrt{\tau_R}}.
\end{equation}
Here $\varphi$ is the standard normal density.
\end{corollary}
The normal probability is most sensitive near the selection boundary. The factor $\Lambda_s$ then translates that probability error into the value of a unilateral correction. On the shallow branch, if $\chi_c=F_{s_c}q_1-q_0\ne0$, the bounded worst-case gain in \eqref{eq:cap-error-gain} tends to $B|\chi_c|m_\varepsilon$ as $\rho\downarrow\rho_c$. No such conclusion follows from small curvature when the limiting loading cancels.

For $n$ independent simulated review outcomes, $\widehat p$ is a Bernoulli frequency and $\E\Reg_i=\Lambda_sp(1-p)/n$. At fixed $p\in(0,1)$ and $\chi_s\ne0$, the expected bounded gain has the same leading term for fixed positive curvature. Uniformly over a sufficiently small near-critical interval with $\chi_c\ne0$, its rate is instead $n^{-1/2}$. \suppsection~\ref{app:capitalization-prior} proves these statements. Simulation error under a specified capitalization law is distinct from error in that law or its input estimates.

%% file: sections/numerics.tex
\section{Numerical illustrations}\label{sec:numerics}\label{sec:allocation}
\subsection{Capitalization uncertainty}
\begin{figure}[htbp]
\centering
\includegraphics[width=\textwidth]{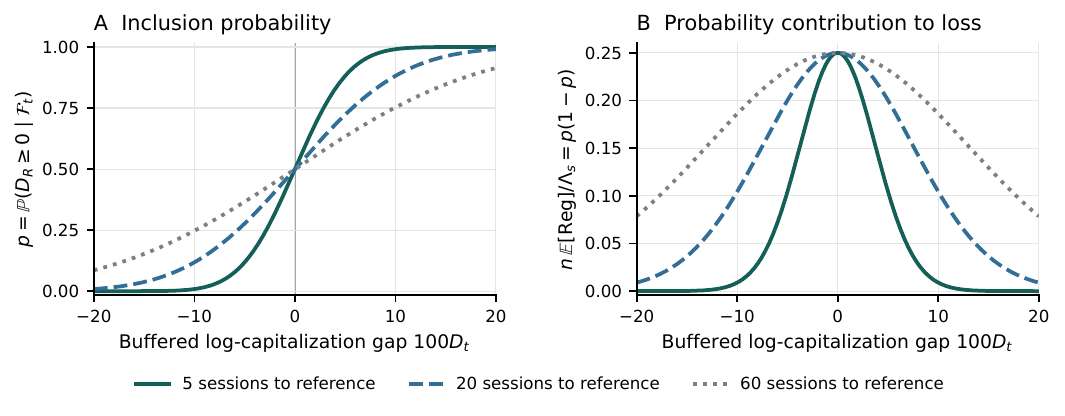}
\caption{Market-cap probabilities and the value of simulation accuracy. Relative annual volatility is $\sigma_D=0.30$, relative log drift is zero, and the reference horizons are $5$, $20$, and $60$ sessions, with $252$ sessions per year. Panel A uses \eqref{eq:cap-prior}. Panel B gives expected loss for a Bernoulli frequency based on $n$ independent draws, normalized by the nonzero multiplier $\Lambda_s$ in \eqref{eq:cap-probability-loss}. The review is revealed before the second block. All parameters are illustrative.}\label{fig:market-cap-prior}
\end{figure}

Figure~\ref{fig:market-cap-prior} shows how distance from the capitalization cutoff and time to reference affect the inclusion probability. With zero relative log drift, uncertainty concentrates around the cutoff as reference approaches. For a fixed verified assessment, the normalized expected sampling loss is $n\E\Reg_i/\Lambda_s=p(1-p)$. The multiplier $\Lambda_s$ accounts separately for the rival's inferential response and the benchmark-demand profile. These calculations use constructed parameters.

The normal crossing probability can be evaluated directly. For the constructed rank event below, we use Monte Carlo to simulate capitalizations and eligibility, apply the selection rule, and average the inclusion indicators. An alternative conditions on the candidate capitalization, computes the inclusion probability by a Poisson-binomial recursion, and then integrates over the candidate with one-dimensional quadrature. We use this alternative to obtain reference probabilities for the simulation comparisons (\suppsection~\ref{app:allocation-replication}). These comparisons assess simulation effort under the maintained capitalization law, rather than the accuracy of that law as a description of MSCI selection.

\subsection{Retention and corrective trades}
\begin{figure}[htbp]
\centering
\includegraphics[width=\textwidth]{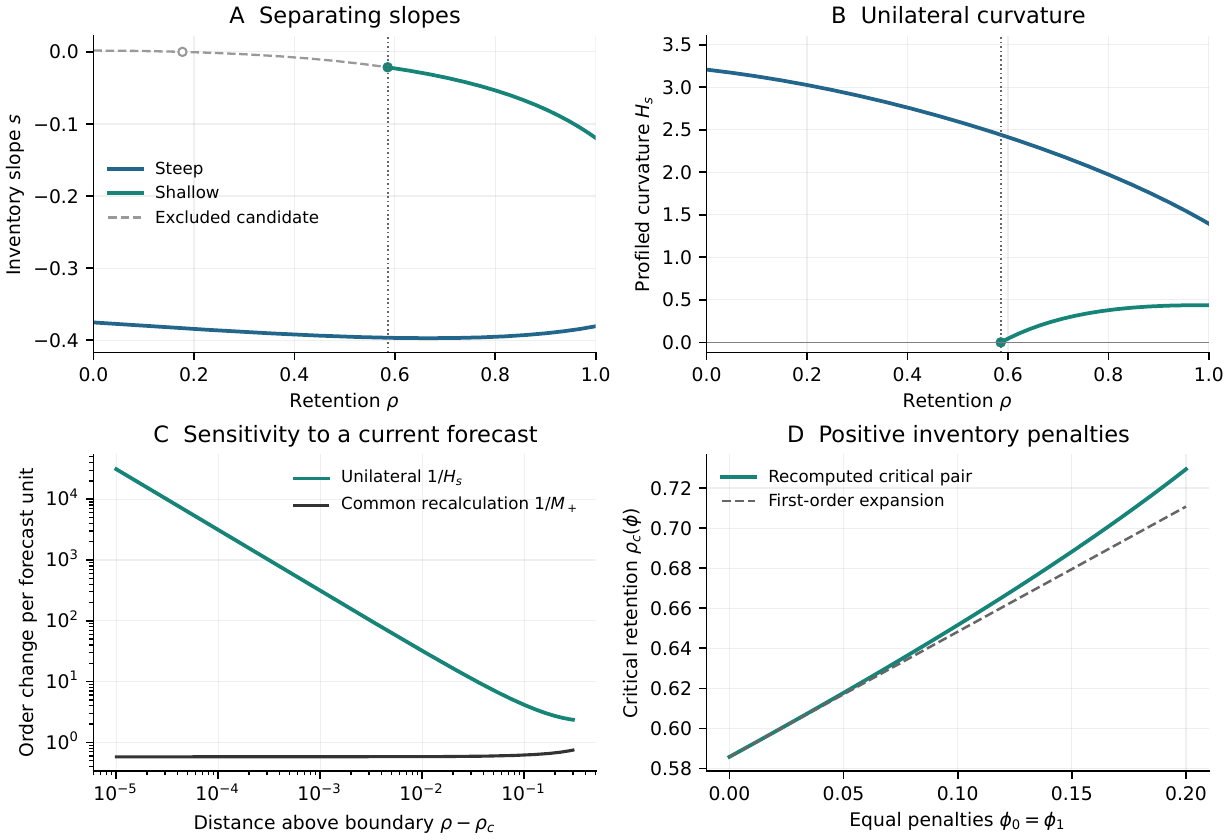}
\caption{Separating profiles and the curvature boundary. Panel A marks excluded stationary candidates in gray. Panel B shows curvature only for verified branches. The shallow zero root at $\rho_0$ is excluded. Panel C compares sensitivities along the valid shallow branch. Panel D numerically recomputes the critical pair with equal positive inventory penalties and compares it with the proved local expansion. The polynomial sign proof is independent of the plotted grid.}\label{fig:retention-boundary}
\end{figure}

Figure~\ref{fig:retention-boundary} summarizes the retention classification and the difference between a unilateral correction and common recalculation of rebalance orders. Execution costs in these experiments are not calibrated to market data.
\input{sections/mechanism_numerics}

\subsection{Forecast ranking and simulation allocation}
The forecast loss can distinguish methods that ordinary coefficient error ranks differently. At full retention, let methods $A$ and $B$ have deterministic errors $(\delta_0,\delta_1)=(\sqrt{0.4},0)$ and $(0,1)$, respectively, with $\omega=0$. Method $A$ has the smaller squared coefficient error. Its unilateral loss is also smaller on the steep branch, $0.1433$ against $0.2065$. The ranking reverses on the shallow branch, where the losses are $0.4567$ and $0.2935$. Indeed, the loss difference is $13/(90H_s)-1/6$, so $A$ is preferable exactly when $H_s>13/15$. The error vectors and primitive costs agree across comparisons. The rival's response to inferred inventory changes which forecast is preferable.

We assess simulation effort by the expected trading loss induced by the estimated probabilities, following the decision-theoretic efficiency framework of Glynn and Whitt~\cite{glynnwhitt1992}.

The same distinction affects the allocation of simulation effort. In public state $j$, suppose an event posterior $p_j$ remains unchanged and unrevealed through the later decision, and write $\alpha_0=a_jp_j$ and $\alpha_1=b_jp_j$. Use a single unbiased simulated frequency for both coefficients, stored as an exogenous public computational input independent of inventory draws. Then $\omega=0$. The expected loss from $n_j$ independent production draws is $w_j/n_j$, where
\begin{equation}\label{comp:mixed-weight}
 w_j=\pi_jp_j(1-p_j)
 \left[\frac{\{a_j+(1-\tau_s)b_j\}^2}{2H_s}
                         +\frac{b_j^2}{2h}\right].
\end{equation}
The shared error between dates is included before squaring. With two equally weighted states, equal Bernoulli variances, and loadings $(a,b)=(1,0)$ and $(0,1)$, the continuous oracle allocates the fraction
\begin{equation}\label{comp:current-share}
 \left[1+\sqrt{(1-\tau_s)^2+H_s/h}\right]^{-1}
\end{equation}
to the current-forecast state. With known positive weights and continuous production budget $M>0$, the unconstrained continuous optimum is $n_j=M\sqrt{w_j}/\sum_k\sqrt{w_k}$. \suppsection~\ref{app:accuracy} gives the integer rule, unequal-cost formula, and finite-simulation guarantee. At full retention, the fractions are $56.85\%$ on the steep branch and $66.35\%$ on the shallow branch. The shallow fraction tends to one near the critical retention.

\begin{figure}[t]
 \centering
 \includegraphics[width=\textwidth]{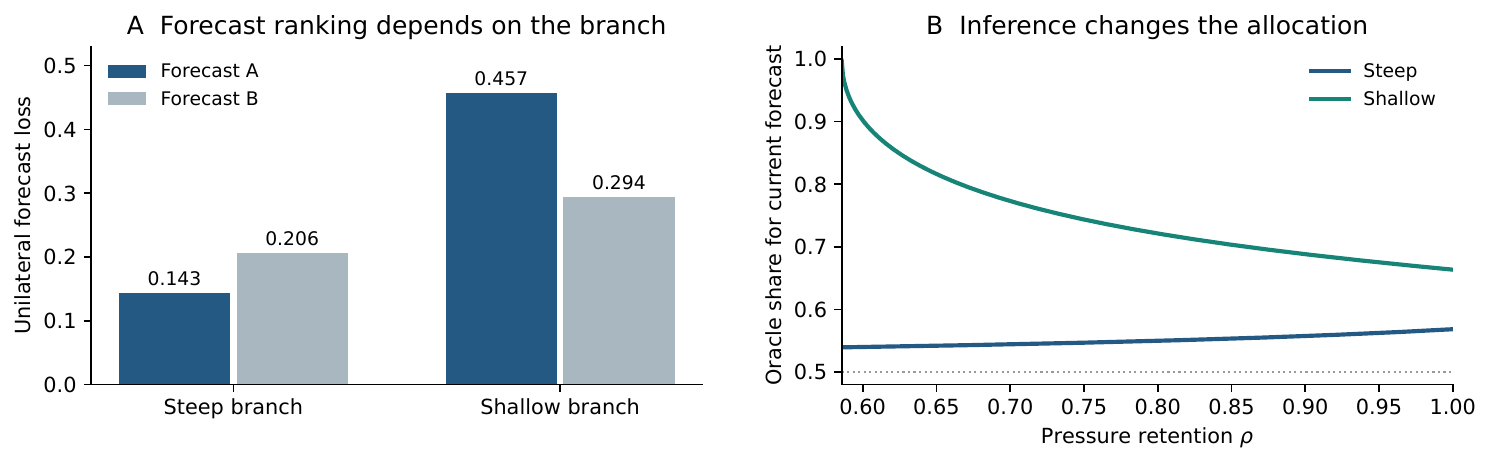}
 \caption{The value of forecast accuracy depends on the rival's inferential response. Panel A uses errors $A=(\sqrt{0.4},0)$ and $B=(0,1)$ at full retention. Lower unilateral forecast loss is preferable. Panel B gives the continuous oracle share in \eqref{comp:current-share} for equally weighted current-only and later-only states with equal Bernoulli variances. Both branches use the same normalized execution costs.}
 \label{fig:forecast-ranking-allocation}
\end{figure}

We next compare feasible allocations in twelve constructed capitalization-rank states. Six affect the current forecast and six affect the later forecast, with identical probabilities in the two groups. An independent pilot uses $32$ draws per state, all charged to the total budget. At $6{,}144$ total draws, the mean expected-loss ratios of the cost-weighted pilot to uniform sampling are $1.0092$, $0.9294$, and $0.6230$ for the steep full-retention, shallow full-retention, and shallow $\rho=0.6$ assessments. Their Monte Carlo standard errors are $0.00043$, $0.00045$, and $0.00033$. Thus the procedure slightly increases loss in the first assessment and reduces it in the other two. At only $480$ total draws, it performs worse than uniform in all three assessments because the pilot leaves only $96$ production draws. \suppsection~\ref{app:allocation-replication} gives the design and the distribution of losses across independent pilots.

Direct minimization of the original trading and liquidation costs agrees with the forecast certificate for current, later, and conditional-law errors as $\rho-\rho_c$ decreases from $10^{-1}$ to $10^{-8}$. It also reproduces the bounded unilateral-correction formula. Each comparison holds the rival's inverse rule and continuation fixed, as required by the certificate.

%% file: sections/mechanism_numerics.tex
\subsection{The size of a corrective trade}\label{sec:mechanism-numerics}
A large correction gain can require a large change in the rebalance position. For inventory standard deviation $\sigma_i>0$, a current error gives
\begin{equation}\label{mechanism:displacement}
 \frac{|\Delta a_i|}{\sigma_i}=\frac{|\delta_0|}{H_s\sigma_i},
 \qquad
 \frac{|\Delta\widehat\theta_i|}{\sigma_i}
 =\frac{|\delta_0|}{H_s|s|\sigma_i}.
\end{equation}
These ratios, and gain divided by $\lambda\sigma_i^2$, are invariant under Proposition~\ref{prop:scale}. At the reference costs, $\sigma_i=1$, $\delta_0=0.01$, and $\rho-\rho_c=10^{-8}$, the unrestricted correction is about $311{,}621$ inventory standard deviations, with gain $1{,}558.1$. A limit $B=0.25$ gives gain approximately $0.0025$, although inferred inventory still shifts by $11.68$ standard deviations. Full support permits these inferences without making them typical.

For $\epsilon=\rho-\rho_c$ and $\delta_0=c_0\epsilon^a$, with $c_0\ne0$ and $a\geq0$,
\begin{equation}\label{mechanism:joint-locality}
 \Delta a_i\sim\frac{c_0}{\kappa}\epsilon^{a-1},
 \qquad
 \Reg_i\sim\frac{c_0^2}{2\kappa}\epsilon^{2a-1}.
\end{equation}
Unrestricted gain diverges for $a<1/2$. For $1/2<a<1$, gain vanishes while the correction diverges. A bounded unrestricted correction requires $\delta_0=O(\epsilon)$ and has gain $O(\epsilon)$. A fixed correction limit instead gives a guarantee uniform over near-critical assessments. The shallow branch provides a stress assessment. The steep branch remains strict, and the MSCI comparison does not select either branch.

%% file: sections/empirical.tex
\section{MSCI return paths and forecast assessment}\label{sec:empirical}
\subsection{Cumulative fit in flow-weighted review baskets}
\begin{figure}[p]
\centering
\includegraphics[width=\textwidth,height=.77\textheight,keepaspectratio]{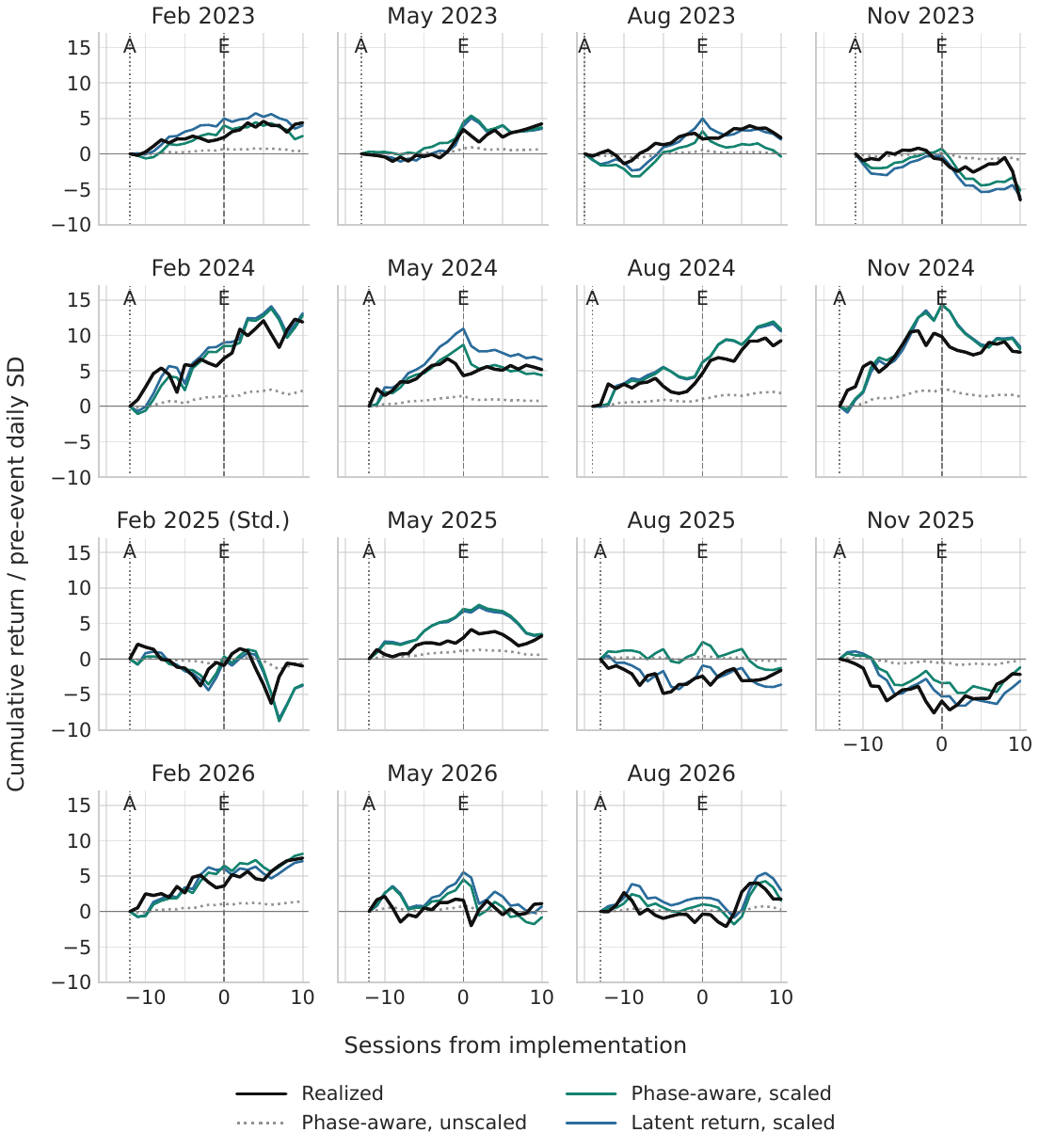}
\caption{Cumulative fits in flow-weighted MSCI review baskets.
Black shows realized returns, dotted gray the unscaled phase-aware forecast,
green its training-scaled version, and blue the scaled latent return forecast.
All paths use the corresponding basket's fixed pre-event standard deviation
and common axes. Dotted lines mark announcement $A$ and dashed lines mark
implementation $E$. Output multipliers are estimated from 2020--2022
training cycles. The fitted paths accumulate sequential one-session
predictions whose states update as returns arrive. All fifteen paths
extend through $E+10$. \suppsection~\ref{app:flow_fit}
gives the basket and calibration definitions.}\label{fig:msci_flow_paths}
\end{figure}

The post-announcement comparisons condition on published review outcomes.
Figure~\ref{fig:msci_flow_paths} compares realized and fitted returns in
fifteen MSCI review cycles from February 2023 through August 2026.
The February 2025 basket comprises US Standard constituents. The other
baskets combine US Standard and Small Cap review classifications.
The baskets include additions, deletions, and changes in
continuing members' index weights. Signed flow estimates are capped
at \$500 million per stock and scaled to one unit each of long and short
exposure. Pre-event SPY beta hedges remain fixed during each review.
Final review flows and complete constituent returns over each plotted
window make this exercise retrospective.

Realized and predicted returns are divided by the same fixed pre-event
basket standard deviation. Squared errors are therefore normalized by
variance, including constituent covariances. Cumulative paths start at zero
at the announcement close $A$ and run through ten sessions after
implementation $E$. The latent return filter uses previous observed
returns. The phase-aware specification also uses signed concentration
measures from the flow and volume data, with separate effects before and
after implementation. Each curve accumulates one-session predictions
formed before the corresponding return. Observed returns update the state
used for subsequent predictions.

Twelve training cycles in 2020--2022 determine the forecast amplitudes.
Matching the variance of fitted training predictions to return variance
gives multipliers of $5.84401$ for the phase-aware forecast and $5.11263$
for the latent return forecast. These multipliers remain fixed during
evaluation. The scaled paths have endpoint correlations of $\FlowPhaseEndpointCorrelation$ and
$\FlowLatentEndpointCorrelation$. Their cumulative path MSEs are $\FlowPhasePathReduction\%$ and $\FlowLatentPathReduction\%$ below the
zero path. Path RMSE, calculated after averaging cycle MSEs, is $\FlowPhasePathRMSE$
and $\FlowLatentPathRMSE$, compared with $\FlowZeroPathRMSE$ for zero.

The scaled phase-aware and latent daily RMSEs are $\FlowPhaseDailyRMSE$ and $\FlowLatentDailyRMSE$,
compared with $\FlowZeroDailyRMSE$ for zero. Responding to previous returns can track a
cumulative movement without predicting its next increment accurately.
We therefore also assess cumulative forecasts from a fixed origin. Transfer tests with the same frozen specification for Nasdaq-100 and S\&P 500 baskets are reported in \suppsection~\ref{app:transfer}, including their weaker results.

\subsection{A price-only forecast comparison}
This comparison uses equal-weight baskets of pure additions minus pure deletions,
with unit long and short legs and fixed pre-event SPY hedges. The inputs
are closing-price returns and review classifications. Each review has at
least two eligible additions and two eligible deletions. Migrations are
classified as reweights. Differences in
constituents and weights account for differences from the realized paths
in Figure~\ref{fig:msci_flow_paths}. \suppsection~\ref{app:empirical} defines
the close-to-close arithmetic returns and basket construction.

The first forecast origin is the close $O_e=A_e+1$. Target sessions run
from $A_e+2$ through $E_e+10$. Constituent eligibility depends only on
observations through the origin, and weights remain fixed thereafter.
Six May and November reviews in 2020--2022 provide the training sample.
The historical comparison evaluates thirteen cycles from February 2023
through May 2026. The review classifications are retrospective.

Each basket return is normalized as
$Y_{e,t}=r_{e,t}/\sqrt{\widehat v_e}$, where $\widehat v_e$ is its fixed
pre-event variance. Daily loss averages squared errors within each cycle
and then weights cycles equally. Fixed-origin loss scores cumulative
return through $E_e+10$, forecast entirely at $O_e$. Four expanding
training folds determine separate daily and endpoint calibrations for a
phase clock, an autoregression, and a return filter. Predictor and
calibration coefficients remain fixed during evaluation. Zero and the
preceding return provide benchmarks without fitted coefficients.

\begin{table}[htbp]
\centering\small
\caption{Price-only forecast errors. Each RMSE is the square root of
mean cycle MSE. The fixed-origin target is cumulative return through
$E+10$. Fitted methods have separate chronological calibrations for the
daily and endpoint objectives.}\label{tab:price_only_summary}
\input{results/price_only/price_only_summary_table}
\end{table}

Zero has the smallest daily loss. Relative daily $R^2$ is $\PriceDailyARPercent\%$ for
the autoregression and $\PriceDailyFilterPercent\%$ for the filter. The filter's mean cycle
MSE difference from zero is $\PriceFilterDifference$, with a paired whole-cycle $95\%$
bootstrap interval of $[\PriceFilterCILow,\PriceFilterCIHigh]$. The phase clock reduces endpoint
MSE by $3.33\%$. Its paired difference is $\PriceClockEndpointDifference$, with a $95\%$
interval of $[\PriceClockEndpointCILow,\PriceClockEndpointCIHigh]$. Covariance shrinkage
and large-return sensitivities leave the filter's daily loss above the
zero benchmark. Endpoint calibration is sensitive to the four validation
pairs. \suppsection~\ref{app:empirical} reports this sensitivity.

The filter identity in \suppsection~\ref{app:filter_null} explains how close
path tracking can coexist with weak daily forecasts. A conditional
Gaussian martingale calculation repeats risk estimation, training, and
calibration. The unscaled filter raises mean daily MSE from $\PriceNullZeroDaily$ to
$\PriceNullFilterDaily$ while reducing mean sequential path MSE from $\PriceNullZeroPath$ to $\PriceNullFilterPath$.
Its median endpoint correlation is $\PriceNullEndpointMedian$, with a central $95\%$ range
of $[\PriceNullEndpointLow,\PriceNullEndpointHigh]$, compared with $\PriceObservedEndpointCorrelation$ in the price-only baskets.
This calculation describes the filter under the specified null.

Connecting return error to the one-date certificate requires an additional
observation assumption. Let $h=h_i>0$ be the one-date curvature in \eqref{eq:one_coefficients}. If an exogenous benchmark increment satisfies
$r^{\rm bmk}=\alpha+\epsilon$, with $\alpha,f$ measurable at the forecast origin and $\E[\epsilon\mid\F]=0$, then
\begin{equation}\label{emp:loss-bridge}
 \E\!\left[\frac{(r^{\rm bmk}-f)^2}{2h}\,\middle|\,\F\right]
 =\frac{(\alpha-f)^2}{2h}+\frac{\Var(r^{\rm bmk}\mid\F)}{2h}.
\end{equation}
For known $h$, the noise term cancels from paired expected loss
differences. A basket return need not equal the game's exogenous
benchmark component. Its squared error therefore does not identify
absolute regret, private inventories, or an equilibrium branch.
Substituting realized future returns also does not recover the
two-date certificate.

%% file: results/price_only/price_only_summary_table.tex
\begin{tabular}{lrrrr}
\toprule
 & \multicolumn{2}{c}{Daily RMSE} & \multicolumn{2}{c}{Fixed-origin endpoint RMSE}\\
Forecast & Normalized & bp & Normalized & bp\\
\midrule
Zero & 0.980 & 190.8 & 5.912 & 999.4\\
Unit lag & 1.404 & 271.8 & 34.879 & 7063.7\\
Phase clock & 0.992 & 204.3 & 5.813 & 979.9\\
AR(1) & 0.982 & 195.3 & 5.938 & 1004.7\\
Return filter & 0.987 & 196.6 & 5.943 & 1005.9\\
\bottomrule
\end{tabular}

%% file: sections/conclusion.tex
\section{Conclusions, discussion, and extensions}\label{sec:conclusion}
Errors in a forecast of index membership can make it worthwhile for one trader to change its orders, even when temporary trading costs are positive. In one equilibrium, the gain can grow large as the share of price impact carried to the next date nears a threshold, while mean orders still respond smoothly to a common forecast change. A cap on the trade change gives a sharp loss bound that is linear in forecast error near this threshold. It also changes the rate at which the worst-case loss falls as the number of samples grows. The other equilibrium stays strict. Which equilibrium traders use remains an open question.

\subsection{Noise in first orders}\label{sec:noisy-execution}
This contrast does not require first orders to reveal all private holdings. Consider independent Gaussian initial inventories $\theta_i\sim N(m_i,\sigma_\theta^2)$ with $\sigma_\theta>0$. Trader $i$ chooses an intended first order $b_i$. A shock, drawn after this choice, gives the executed order
\begin{equation}\label{noisy:execution}
 a_i=b_i+Z_i,\qquad Z_i\sim N(0,\sigma_z^2),\quad \sigma_z>0,\qquad
 \varepsilon=\sigma_z^2/\sigma_\theta^2.
\end{equation}
Both executed orders become public before the second choice. Each trader knows its actual holding and its own order history. The shocks are independent of each other, inventories, and public news. Their law stays the same after any change in a trader's rules. Traders cannot foresee, cancel, or rescale the shocks. Neither intended orders nor shocks are public on their own, and no further signal reveals the rival's inventory. Costs are charged on executed orders, as in the original model.

For $b_i^*=c_i+s(\theta_i-m_i)$, the public mean estimate of initial inventory is $m_i+K_{\rm n}(a_i-c_i)$, with $K_{\rm n}=s/(s^2+\varepsilon)$ and residual inventory variance $\sigma_\theta^2\varepsilon/(s^2+\varepsilon)>0$. Price pressure adds no news beyond the executed orders. The trading rules and the slope of this mean estimate must be solved together.

\begin{proposition}[A local equilibrium with private holdings]\label{prop:noisy-local}
Use the reference costs \eqref{region:normalization}, zero initial pressure, and no outside orders or pressure innovations. Public return inputs have finite second moments and are independent of inventories and execution shocks. For every sufficiently small $\varepsilon>0$, a smooth stationary branch passes through
\begin{equation}\label{noisy:critical-main}
 \rho_c=2-\sqrt2,\qquad
 s_c(\varepsilon)=\frac{s_c-\sqrt{s_c^2-4\varepsilon}}2,
 \qquad s_c=\frac{163-116\sqrt2}{49}.
\end{equation}
Along this branch,
\begin{equation}\label{noisy:curvature-expansion}
 H=\kappa(\varepsilon)(\rho-\rho_c)+O((\rho-\rho_c)^2),
 \qquad \kappa(\varepsilon)>0.
\end{equation}
The matrix that determines mean orders stays invertible. The branch gives strict perfect Bayesian equilibria just above $\rho_c$ and a non-strict equilibrium at $\rho_c$. Rival inventory remains partly private at the second choice. A nearby strict equilibrium continued from the original steep branch also persists.
\end{proposition}

\suppsection~\ref{app:noisy-execution} proves the claim against all changes in one trader's rules whose orders have finite second moments. The proof uses the original costs and keeps track of both actual and inferred holdings at each private history. The slope of intended orders changes so that $K_{\rm n}=1/s_c$, leaving the threshold for impact persistence unchanged. The range $0\leq\varepsilon\leq\varepsilon_*:=s_c^2/4$ in which this formula is real extends beyond the local result. For $\varepsilon>\varepsilon_*$, no stationary common-slope profile has $H=0$. This rules out zero curvature in that class. It does not bound curvature away from zero or describe all other equilibria.

Keep the rival's trading and inference rules fixed. On a strict branch, if only the current return coefficient is corrected by $\delta$, the intended first order changes by $\delta/H$ and the gain is $\delta^2/(2H)$. A cap $B$ on that change gives $G_B(-\delta,H)$ and the sharp supremum $B|\delta|$ along the local branch. The cap applies to the intended change. Executed orders remain unbounded. The sampling rates in Corollary~\ref{bounded:sampling} still hold when the draws are independent of inventories and execution shocks and later inputs are exact.

\begin{figure}[htbp]
\centering
\includegraphics[width=\textwidth]{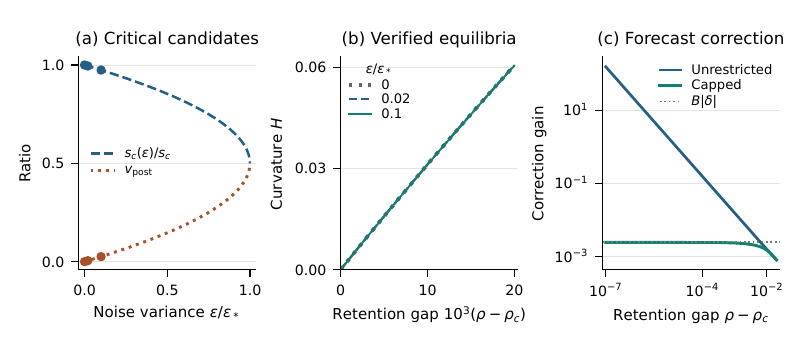}
\caption{The effect of noise in first orders at the reference costs. Panel A plots the algebraic critical curve and the share of inventory variance left after the first orders. Its markers give the small noise levels used in panel B. All plotted stationary profiles there pass the checks for equilibrium. Panel C compares gains with and without a cap on the first trade change at $\varepsilon/\varepsilon_*=0.10$, $\delta=0.01$, and $B=0.25$. These plots show how the model responds to noise. They are not fitted to MSCI returns. \suppsection~\ref{app:noisy-execution} gives the checks and defines the inputs.}\label{fig:noisy-execution}
\end{figure}

\subsection{What the data show and next steps}
The MSCI forecasts track cumulative returns closely. Their daily errors exceed those of a zero-return forecast. This study does not fit the membership prior or the variances of private holdings and order noise. Estimating the two variances requires an observation model linking intended orders, executed orders, and holdings. The share of price impact carried forward must be measured over the gap between trade dates. The noise extension shows how these inputs affect the model. It remains to find the full set of branches for larger noise, study the point where the roots in \eqref{noisy:critical-main} merge, and prove positive lower bounds on curvature in specified regions with larger noise.

%% file: sections/notation_appendix.tex
\section{Notation and domain conventions}\label{app:notation}
Calendar dates and trading-block indices are distinct. In the capitalization
model, $t$ is calendar time and $R,A,E$ are the reference date, announcement
date, and implementation close. In the trading game, $t=0,\ldots,T$ is a
block index. For the two-date game, blocks $0,1$ are discretionary and block
$2$ is the compulsory unwind. An empirical expression such as $A+1$ counts
trading sessions. A provider's effective opening can occur after the
implementation close $E$.

% Keep the longtable destination distinct from SIAM's automatic float anchors.
\begingroup
\renewcommand{\theHtable}{notation.\arabic{table}}
\begin{longtable}{@{}p{.22\textwidth}p{.73\textwidth}@{}}
\caption{Additional notation, domains, and distinctions.}\label{tab:notation_full}\\
\toprule
Symbol & Definition or restriction\\
\midrule\endfirsthead
\toprule Symbol & Definition or restriction\\\midrule\endhead
\bottomrule\endfoot
$F_t,K_t$ & Positive candidate and comparison capitalizations, in the same currency and with the selection rule's share-count convention.\\
$D_t,b_{\rm cut}$ & Buffered log gap $\log(F_t/K_t)-b_{\rm cut}$ and fixed real buffer.\\
$I,p_t$ & Selection indicator $I\in\{0,1\}$ and coherent public posterior $p_t=\E[I\mid\F_t]\in[0,1]$.\\
$\mu_D,\sigma_D,\tau_R$ & Relative log drift, relative volatility, and years to reference. The normal formula requires $\sigma_D>0$ and $\tau_R>0$.\\
$\rho_{FK}$ & Capitalization-return correlation in $[-1,1]$, distinct from impact retention $\rho\in[0,1]$.\\
$\mathfrak d,\zeta_t^{\rm ev},S_t^{\rm bmk}$ & Deterministic displacement amplitude, deterministic event profile, and benchmark component $S_t^{\rm bmk}=\mathfrak d\zeta_t^{\rm ev}p_t$.\\
$q_r,\mathbf q$ & Real holding-interval loading $q_r=\mathfrak d(\zeta_{t_{r+1}}^{\rm ev}-\zeta_{t_r}^{\rm ev})$. The separate cost vector is $\mathbf q=(\eta_0/\lambda,\eta_1/\lambda,\phi_0/\lambda,v/\lambda)$.\\
$\F_t,\mathcal I_{i,t}$ & Exogenous public information and trader $i$'s information, including its actual type and observed order history.\\
$\alpha_t,\bar\alpha_1$ & Public expected benchmark increment and maintained mean $\bar\alpha_1=\E[\alpha_1\mid\F_0]$. Public inputs are square-integrable.\\
$\theta_i,m_i,x_{i,t}$ & Private initial inventory, public initial mean, and actual inventory. Inventories and orders are signed real quantities.\\
$a_i,c_i,s$ & First order, its public mean, and nonzero common separating slope, with $a_i^*=c_i+s(\theta_i-m_i)$.\\
$\widehat\theta_i,\widehat x_i$ & Type and date-1 holding inferred by a rival using the retained inverse rule. After a deviation, $\widehat x_i$ need not equal $\theta_i+a_i$.\\
$u_{i,1},v_j,v_t^C$ & Own last discretionary order, the rival's last order in local proof notation, and exogenous outside order, respectively.\\
$L,v$ & Common liquidation coefficient $L\geq0$ and effective final inventory coefficient $v=L+\phi_1\geq0$.\\
$b,c,h,d$ & $b=1-\rho$, $c=\lambda b$, $h=\eta_1+\phi_1+L+2c>0$, and $d=\phi_1+L+c$. In the one-date result, $h_i,d_i$ use that date's costs.\\
$k,\ell,g,\beta$ & Continuation coefficients in \eqref{region:last-coefficients}. The scalar $g$ is not the event profile $\zeta_t^{\rm ev}$.\\
$r_s,\tau_s,A_s,H_s$ & Rival-response derivative, last-order response loading, first-order type coefficient, and profiled first-order curvature. Their definitions are \eqref{region:profile-coefficients}.\\
$M_\pm$ & Eigenvalues of the system for the two mean first orders. Verification requires $M_+M_-\ne0$.\\
$F_s$ & Conditional-mean coefficient in \eqref{region:mean-coefficients}, distinct from capitalization $F_t$.\\
$H_s$ & A candidate's curvature can be real. Verified equilibria require $H_s\geq0$. Unrestricted quadratic loss formulas require $H_s>0$.\\
$\widetilde\alpha_t,\widetilde{\bar\alpha}_1$ & Public approximate coefficients and a prescribed surrogate mean. The latter need not equal the maintained conditional expectation of the former.\\
$\delta_t,\omega,e_0$ & $\delta_t=\alpha_t-\widetilde\alpha_t$, $\omega=\E[\widetilde\alpha_1\mid\F_0]-\widetilde{\bar\alpha}_1$, and the first-date residual in \eqref{cert:e0}.\\
$B,\Delta,G_B$ & Initial-correction limit $B>0$, correction $\Delta\in[-B,B]$, and the optimized constrained gain in \eqref{eq:bounded_gain}.\\
$M,M_{\rm tot},n_j$ & Production and total simulation budgets and state-$j$ production draws. Continuous formulas use positive real counts. Implementable counts are integers with stated minima.\\
$\mathfrak m,\mathfrak b$ & Local linear coefficients in the primitive last-date cost. These are not budgets or correction limits.\\
$a_{\rm qty}$ & Positive change of quantity units in Proposition~\ref{prop:scale}.\\
$b_i,Z_i,\varepsilon$ & Intended first order, independent Gaussian execution shock, and noise ratio $\varepsilon=\sigma_z^2/\sigma_\theta^2$. The intended order $b_i$ is distinct from $b=1-\rho$.\\
$K_{\rm n},A_{\rm n},H$ & Noisy-model posterior coefficient, profiled type coefficient, and curvature, with $K_{\rm n}=s/(s^2+\varepsilon)$. These specialize to the exact-observation coefficients as noise vanishes along the stated branch.\\
$\widehat\sigma_e,Y_{e,t}$ & Fixed pre-event basket standard deviation and standardized daily return. Summed $Y_{e,t}$ is not standardized by a horizon-specific variance.\\
$q_i^{\rm flow},d_t^{\rm vol}$ & Empirical capped signed dollar flow and lagged signed-return feature, distinct from benchmark loading $q_r$ and forecast error $\delta_t$.\\
\end{longtable}
\endgroup

%% file: sections/static_proof.tex
\section{The one-date equilibrium}\label{app:bayes-one}
Let $\mathcal H_i=L^2(\F_0\vee\sigma(\theta_i))$ and $\mathcal H=\bigoplus_i\mathcal H_i$, with inner product $\langle u,v\rangle=\sum_i\E[u_iv_i]$. The structural coefficients $c,h_i,d_i$ in \eqref{eq:one_coefficients} are deterministic. The public term $e$ may be random and belongs to $L^2(\F_0)$. Define $(\mathcal Au)_i=h_iu_i+c\sum_{j\ne i}\E[u_j\mid\F_0,\theta_i]$ and let $f$ denote the right side of \eqref{eq:correlated_static}.

Conditional expectation is an $L^2$ contraction, so $\mathcal A$ is bounded. For $u,v\in\mathcal H$, the tower property gives
$\E[u_i\E(v_j\mid\F_0,\theta_i)]=\E[u_iv_j]$.
The operator is therefore self-adjoint, and its quadratic form is \eqref{eq:static_coercive}. Since $h_i-c>0$, the bounded coercive bilinear form has a unique variational solution to $\mathcal Au=f$. Equivalently, $\frac12\langle u,\mathcal Au\rangle-\langle u,f\rangle$ has a unique minimizer in $\mathcal H$.

For fixed rivals, the derivative of trader $i$'s conditional objective is $(\mathcal Au)_i-f_i$ and its curvature is $h_i>0$. The variational solution is thus a best response at almost every private history. Any equilibrium must satisfy the same equations, proving uniqueness. Conditioning also on an independent private random variable leaves the same pointwise minimizer. Randomization with positive conditional variance adds positive cost and cannot improve the response. This proves Proposition~\ref{prop:one_date}.

For a jointly Gaussian conditional prior with mean $m$ and covariance $\Sigma$, suppose $\Sigma_{ii}>0$, allowing $\Sigma$ to be singular. The equilibrium is $u_i=\mu_i+q_i(\theta_i-m_i)$. The means satisfy \eqref{eq:one_means}, and the slopes satisfy
\begin{equation}\label{eq:gaussian_correlated_slopes}
 h_i\Sigma_{ii}q_i+c\sum_{j\ne i}\Sigma_{ij}q_j
 =-d_i\Sigma_{ii}-\frac\lambda2\sum_{j\ne i}\Sigma_{ij}.
\end{equation}
This follows by substituting the Gaussian conditional mean into \eqref{eq:correlated_static}. The slope matrix
$\diag((h_i-c)\Sigma_{ii})+c\Sigma$ is positive definite. The affine candidate therefore exists and, by uniqueness, is the equilibrium among all square-integrable strategies. Zero cross-covariances give $q_i=-d_i/h_i$. The mean matrix is $\diag(h_i-c)+c\1\1^{\mathsf T}$, which is also positive definite.

The forecast correction in Proposition~\ref{cert:one_date} keeps this joint prior fixed. A wrong dependence specification changes the conditional expectations in \eqref{eq:correlated_static} and generally creates a residual that depends on the trader's type. The scalar forecast certificate does not cover that change.

%% file: sections/market_cap_proofs.tex
\section{Capitalization probabilities and trading loss}\label{app:capitalization-prior}
\subsection{Probability closure and equilibrium coefficients}
For fixed comparison identities, write
\[
 \frac{dF_t}{F_t}=\mu_Fdt+\sigma_FdW_t^F,\qquad
 \frac{dK_t}{K_t}=\mu_Kdt+\sigma_KdW_t^K,\qquad
 d\langle W^F,W^K\rangle_t=\rho_{FK}dt.
\]
It\^o's formula gives the drift and variance in \eqref{eq:cap-gap}--\eqref{eq:cap-prior}. The threshold formula follows from the conditional normal law of $D_R$. When $\sigma_D=0$, the deterministic drifted terminal gap gives the indicator directly. At reference, the same convention uses $\1_{\{D_R\geq0\}}$. The displayed normal formula is used only when its denominator is positive.

For any fixed event $I$, the bounded process $p_t=\E[I\mid\F_t]$ is a martingale. Therefore
\[
 \E[\mathfrak d\zeta_{t_{r+1}}^{\rm ev}p_{t_{r+1}}-\mathfrak d\zeta_{t_r}^{\rm ev}p_{t_r}\mid\F_{t_r}]
 =\mathfrak d(\zeta_{t_{r+1}}^{\rm ev}-\zeta_{t_r}^{\rm ev})p_{t_r},
 \qquad
 \E[q_1p_1\mid\F_0]=q_1p_0.
\]
The benchmark innovations have mean zero conditional on private types and submitted orders because the public process is exogenous and independent of those types. The amplitude and event profile are deterministic. These properties are needed for this reduction. Equation~\eqref{eq:reference-mixture} is the law of total probability with posterior reference-date weights. Normal terms require the stated conditional Gaussian law. The identity does not justify fixed weights when observations contain information about the provider's selected date.

To prove Proposition~\ref{prop:prior-closure}, inspect \eqref{region:last-coefficients}, \eqref{region:profile-coefficients}, and \eqref{region:mean-coefficients}. These coefficients depend only on costs, retention, and $s$. The public probability enters \eqref{region:means} through
$\alpha_0-F_s\bar\alpha_1=(q_0-F_sq_1)p_0$.
Changing $p_0$ therefore shifts both right-hand sides by the same amount. The common-direction eigenvalue is $M_+$, which proves \eqref{eq:prior-mean-response}. Since $p_t$ is bounded, the public coefficients retain finite second moments. The inference and direct-cost verification arguments are otherwise unchanged. The conclusion concerns coefficients and curvature, not equality of orders or costs across priors.

\subsection{Sharp probability and loss bounds}
For $a>0$, the function $f_a(z)=\Phi(z+a)-\Phi(z)$ has derivative $\varphi(z+a)-\varphi(z)$. It increases for $z<-a/2$ and decreases for $z>-a/2$. Its maximum is $2\Phi(a/2)-1$. The assertion is immediate when $a=0$. Symmetry gives the same bound for a negative shift, and the maximum increases with the shift magnitude. Taking $a=\varepsilon/(\sigma_D\sqrt{\tau_R})$ proves
\[
 \sup_{D,\,|e|\leq\varepsilon}|p(D+e)-p(D)|=m_\varepsilon.
\]
For $e=\varepsilon$, equality occurs at $D+\mu_D\tau_R=-\varepsilon/2$. The same pair attains both gain bounds because $G_B(e,H)$ is even and nondecreasing in $|e|$. Taylor expansion of $p(D+e)$ proves \eqref{eq:cap-loss-local}. This establishes Corollary~\ref{cor:cap-error}. The convenient bound
\[
 m_\varepsilon\leq\min\left\{1,\frac{\varepsilon}{\sqrt{2\pi}\sigma_D\sqrt{\tau_R}}\right\}
\]
follows from the maximum normal density. Close to reference, sensitivity concentrates near the cutoff. For any fixed nonzero gap and zero log drift, the local probability derivative tends to zero as $\tau_R\downarrow0$.

In the revealed-event case, $\delta_0=q_0(p-\widehat p)$, $\delta_1=0$, and $\omega=q_1(p-\widehat p)$. Equation~\eqref{cert:e0} gives \eqref{eq:cap-probability-loss}. Along the reference shallow branch, $H_s\downarrow0$ and $F_s\to F_{s_c}=-\sqrt2/12$. Continuity of $G_B$ at zero curvature proves the stated limit when $q_0,q_1$ are fixed. If $\chi_c=0$, that limit is zero, so small curvature alone does not give a nonzero limiting gain.

\subsection{Simulation error near the curvature boundary}
Let $\widehat p_n$ average $n$ independent Bernoulli variables with $p\in(0,1)$. Since $\E(p-\widehat p_n)^2=p(1-p)/n$, unrestricted expected loss is $\Lambda_sp(1-p)/n$. At fixed $H_s>0$ and $\chi_s\ne0$, the clipping argument of \suppsection~\ref{bounded:proofs}, with loading $\chi_s$, gives
\begin{equation}\label{cap:fixed-sampling}
 \E\Reg_i^B\sim\frac{\chi_s^2p(1-p)}{2H_sn}.
\end{equation}

Fix a sufficiently small $\epsilon_\rho>0$ and consider the verified shallow branch on $(\rho_c,\rho_c+\epsilon_\rho]$. The error loading is continuous on the closed interval, so it has a finite absolute maximum $C_\chi$. Since $G_B(e,H)\leq B|e|$,
\[
 \sup_{\rho\in(\rho_c,\rho_c+\epsilon_\rho]}\E\Reg_i^B
 \leq BC_\chi\sqrt{p(1-p)/n}.
\]
For each $n$, taking $\rho\downarrow\rho_c$ gives a lower bound for this supremum of
$B|\chi_c|\E|p-\widehat p_n|$.
The central limit theorem and uniform integrability imply
\[
 \sqrt n\,\E|p-\widehat p_n|\longrightarrow
              \sqrt{2p(1-p)/\pi}.
\]
If $\chi_c\ne0$, these bounds prove the uniform $n^{-1/2}$ rate. This result permits a changing loading along the branch. It does not replace that loading by a constant or require an equilibrium at zero curvature after imposing the correction limit.

%% file: sections/region_proofs.tex
\Needspace{6\baselineskip}
\section{Proofs for the two-date parameter region}\label{app:region-proofs}

\subsection{Beliefs and direct-cost verification}\label{app:region-verification}
For the mean orders in Proposition~\ref{prop:region-verification}, define
\begin{align}\label{region:mean-coefficients}
 C_s&=\lambda(1/2-\rho)-\tau_s c,&D_s&=-\rho-\tau_s b,\nonumber\\*
 P_s&=A_s+C_s\ell,&Q_s&=\lambda(1-\tau_s)/2+C_s k,\nonumber\\*
 R_s&=\rho\lambda(D_s+C_sg),&F_s&=\tau_s-1+C_s\beta.
\end{align}
The mean offsets solve
\begin{equation}\label{region:means}
\begin{gathered}
 (\eta_0+\lambda+P_s+R_s)c_i
 +(\lambda/2+Q_s+R_s)c_j
=\alpha_0-F_s\bar\alpha_1-P_sm_i-Q_sm_j,\quad j\ne i,\\
 M_+=\eta_0+3\lambda/2+P_s+Q_s+2R_s,\qquad
 M_-=\eta_0+\lambda/2+P_s-Q_s.
\end{gathered}
\end{equation}
The last two quantities are the eigenvalues of the mean-order system.

Condition on initial public information and the trader's type. Write $x,z$ for its actual and inferred rival holdings at date 1, $u,v_j$ for their last orders, and $Y$ for pressure. Substitution in \eqref{eq:stage}--\eqref{eq:terminal} gives
\begin{align}\label{region:last-square}
 L_{i,1}+G_i&=\frac h2\left(u+\frac{\mathfrak m}{h}\right)^2
 +\frac{\phi_1+L+\lambda}{2}x^2+\mathfrak b x-\frac{\mathfrak m^2}{2h},\nonumber\\
 \mathfrak m&=dx+\frac\lambda2z+cv_j+bY-\alpha_1,
 \qquad
 \mathfrak b=\frac\lambda2z+\lambda(1/2-\rho)v_j-\rho Y-\alpha_1.
\end{align}
The unique best response is $-\mathfrak m/h$. At inferred holdings, the coupled equations have diagonal $h$ and off-diagonal $c$, giving \eqref{region:last-coefficients}. Replacing the trader's inferred holding by its actual holding changes $\mathfrak m$ by $d(x-\widehat x_i)$ and gives \eqref{region:continuation}.

For $s\ne0$, the type-to-order maps are bijections. Their inverses recover types almost surely, making the public point masses a conditional type law without a density assumption. Independent exogenous information preserves this law after the date-1 signal. Full support gives positive probability to every open set of order pairs.

For a perturbation justification at all private histories, add independent Gaussian order errors of variance $\nu^2$ solely for this belief calculation. Given a rival order with inverse type $z$, the likelihood of type $t$ is proportional to $\exp\{-s^2(t-z)^2/(2\nu^2)\}$. Under prior $\pi$, the posterior second moment about $z$ is at most, for every $\epsilon>0$,
\begin{equation}\label{region:posterior-bound}
 \epsilon^2+
 \frac{\int(t-z)^2\,\pi(dt)}{\pi\{|t-z|<\epsilon/2\}}
 \exp\!\left\{-\frac{3s^2\epsilon^2}{8\nu^2}\right\}.
\end{equation}
Full support makes the denominator positive. Taking $\nu\downarrow0$ and then $\epsilon\downarrow0$ proves concentration. Independence gives the same conclusion at private histories, including discrepancies between actual and inferred own types. This justifies beliefs without asserting equilibrium of the perturbed games.

Let $a$ be trader $i$'s first order and let $a_j=c_j+s(\theta_j-m_j)$ be its rival's. Along a unilateral deviation,
\begin{align*}
 x&=\theta_i+a,&z&=\theta_j+a_j,&Y&=\rho\lambda(a+a_j),\\
 \widehat x_i&=m_i+(a-c_i)/s+a,&
 v_j&=kz+\ell\widehat x_i+gY+\beta\alpha_1.
\end{align*}
After optimizing $u$, the conditional cost is
\begin{equation}\label{region:profile-objective}
 J_i(\theta_i,a)=\E\!\left[
 \frac{\eta_0+\lambda}{2}a^2+\frac\lambda2aa_j-\alpha_0x
 +\frac{Q_0}{2}x^2+\mathfrak b x-\frac{\mathfrak m^2}{2h}
 \,\middle|\,\F_0,\theta_i\right].
\end{equation}
All terms are integrable by the finite-second-moment assumptions. Holding $(\theta_j,\alpha_1)$ fixed while differentiating gives
$\partial_av_j=r_s$, $\partial_a\mathfrak b=f_s$, and $\partial_a\mathfrak m=h\tau_s$.
Consequently,
\begin{align}\label{region:profile-gradient}
 \partial_a J_i
 =\E\!\big[&(\eta_0+\lambda)a+\lambda a_j/2-\alpha_0+A_sx
 +\lambda(1-\tau_s)z/2\nonumber\\
 &+C_sv_j+D_sY+(\tau_s-1)\alpha_1
 \,\big|\,\F_0,\theta_i\big].
\end{align}
Its coefficient on $\theta_i$ is $A_s$, and its coefficient on $a$ is
\[
 \eta_0+\lambda+A_s+C_sr_s+\rho\lambda D_s
 =\eta_0+\lambda+Q_0+2f_s-h\tau_s^2=H_s.
\]
The derivative vanishes at $a=c_i+s(\theta_i-m_i)$ for every type if and only if the slope and mean equations hold. Substitution at $(\theta_i,a)=(m_i,c_i)$ gives \eqref{region:means}. The mean system is invertible precisely when $M_+M_-\ne0$.

Completing this quadratic and \eqref{region:last-square} proves \eqref{region:verification-gap} for all measurable square-integrable deviations, with private randomization handled by conditioning and averaging. At $H_s=0$, the slope equation forces $A_s=0$ and the mean equations cancel the remaining derivative, leaving a constant objective. For $H_s<0$, the profiled cost is unbounded below as $|a|\to\infty$.

Mean offsets are linear in $m_1,m_2,\alpha_0,\bar\alpha_1$, and Jensen's inequality gives $\E\bar\alpha_1^2\leq\E\alpha_1^2$. Candidate orders, inverse types, and continuations therefore have finite second moments. Bayesian beliefs, optimal continuation at every private history, and the cost identity prove Proposition~\ref{prop:region-verification}.

\subsection{Exact classification on the retention interval}\label{app:region-signs}
For \eqref{region:normalization}, direct simplification gives \eqref{region:cleared-equation} with
\begin{align}\label{region:polynomials}
 a_2(r)&=8r^7-116r^6+652r^5-1572r^4+250r^3
                 +6641r^2-12632r+7363,\nonumber\\*
 a_1(r)&=-4r^6+58r^5-222r^4-88r^3+2165r^2-4362r+2750,\nonumber\\*
 a_0(r)&=-(2r^2-6r+1)(2r^3-14r^2+16r+5).
\end{align}
Here $r$ denotes retention, not the response coefficient $r_s$. The discriminant is
\begin{align}\label{region:discriminant}
 a_1^2-4a_2a_0&=9(r-4)^2(r-2)^2\mathcal D(r),\nonumber\\
 \mathcal D(r)&=16r^8-208r^7+884r^6-648r^5-4628r^4
       +9140r^3+5084r^2-22728r+13385.
\end{align}
The exact positivity checks below establish two simple real roots throughout $[0,1]$. Since $a_1,a_2>0$, the lower root is negative. The upper root is positive below $\rho_0$, zero at $\rho_0$, and negative above it.

For completeness, the sign certificates use the Bernstein representation on $[0,1]$. If $p(r)=\sum_{k=0}^np_kr^k$, its Bernstein coefficients are
\begin{equation}\label{region:bernstein}
 B_j(p)=\sum_{k=0}^j p_k\frac{\binom jk}{\binom nk},
 \qquad
 p(r)=\sum_{j=0}^nB_j(p)\binom njr^j(1-r)^{n-j}.
\end{equation}
The basis is nonnegative and sums to one. Table~\ref{tab:region-sign-certificates} gives exact lower bounds obtained from these coefficients. The auxiliary polynomials used in the table are
\begin{align}\label{region:auxiliary-polynomials}
 T(r)&=2r^3-14r^2+16r+5,\qquad U(r)=2r^3-3r^2-10r+14,\nonumber\\
 V_+(r)&=64r^{10}-912r^9+5048r^8-12492r^7+7160r^6
             +28354r^5\nonumber\\
 &\quad-53374r^4+15084r^3+19167r^2+7809r-17096,\nonumber\\
 V_-(r)&=4r^6-4r^5-274r^4+1598r^3\nonumber\\
 &\quad-3270r^2+1953r+389.
\end{align}
\begin{table}[htbp]
\centering\small
\caption{Exact polynomial positivity certificates on $[0,1]$. Each entry is the minimum of the Bernstein coefficients in \eqref{region:bernstein}.}\label{tab:region-sign-certificates}
\begin{tabular}{lrrrrrrr}
\toprule
Polynomial & $a_2$ & $a_1$ & $\mathcal D$ & $T$ & $U$ & $-V_+$ & $V_-$\\
\midrule
Degree & 7&6&8&3&3&10&6\\
Minimum coefficient &594&297&297&5&3&1188&389\\
\bottomrule
\end{tabular}
\end{table}

To locate possible curvature and mean singularities, let $E(r)=2r^2-6r+1$ and define the polynomial numerators
\begin{align*}
 N_A&=12s(r-4)(r-2)(2r-5)A_s,\\
 N_+&=36s(r-4)(r-2)^2M_+,\qquad
 N_-=12s(r-4)^2(r-2)M_-.
\end{align*}
All displayed denominators are nonzero on the domain $s\ne0$, $r\in[0,1]$. Exact elimination in $s$ gives
\begin{align}\label{region:resultants}
 \operatorname{Res}_s(\mathcal P,N_A)
 &=-36(r-4)^2(r-2)^2(r^2-4r+2)E(r)^2U(r),\nonumber\\
 \operatorname{Res}_s(\mathcal P,N_+)
 &=18(r-4)^2(r-2)^2E(r)V_+(r),\nonumber\\
 \operatorname{Res}_s(\mathcal P,N_-)
 &=18(r-4)^3(r-2)^2E(r)V_-(r).
\end{align}
Equations \eqref{region:bernstein}--\eqref{region:resultants} give finite algebraic sign certificates in exact rational arithmetic.

At a stationary root, $H_s=0$ implies $A_s=0$. The first resultant and Table~\ref{tab:region-sign-certificates} therefore restrict a curvature zero to $\rho_0$ or $\rho_c$. At $r=\rho_0$, $\ell=0$, and the original expressions reduce to
\begin{align}\label{region:zero-artifact}
 A_s&=\frac{13+11\sqrt7}{36}>0,&
 H_s&=\frac{317+67\sqrt7}{162}>0,\nonumber\\
 M_+&=\frac{173+49\sqrt7}{81}>0,&
 M_-&=\frac{16+2\sqrt7}{9}>0.
\end{align}
Thus the original slope equation is $sH_s+A_s=0$, with one nonzero negative solution. The additional zero of the cleared quadratic is inadmissible. It has no inverse type map.

At $r=\rho_c$, substitution gives $A_{s_c}=H_{s_c}=0$ and
\begin{equation}\label{region:critical-polynomial-derivative}
 \partial_s\mathcal P(s_c,\rho_c)=390+294\sqrt2>0.
\end{equation}
Because $a_2>0$, this identifies $s_c$ as the upper root. At this retention, $N_A$ is a nonconstant linear polynomial in $s$, so the lower root cannot also have zero curvature. The steep branch therefore has no curvature zeros on $[0,1]$.

The remaining signs follow without approximation. At $r=0$,
\begin{equation}\label{region:endpoint-zero}
 \mathcal P=7363s^2+2750s-5,\quad
 A_s=\frac{575s-1}{480s},\quad
 M_+=\frac{2279s-1}{576s},\quad M_-=\frac{935s-1}{384s}.
\end{equation}
The negative root has $A_s>0$, hence $H_s=-A_s/s>0$. The positive root lies in $(1/575,1/500)$, so $A_s>0$ and $H_s<0$. Both mean eigenvalues are positive at both roots. Although the upper root vanishes at $\rho_0$, its curvature has the common one-sided limit
\begin{equation}\label{region:artifact-limit}
 \lim_{r\to\rho_0}H_{s_{\rm sh}(r)}
 =-\frac{21}{8}-\frac{5\sqrt7}{4}<0.
\end{equation}
One way to verify this limit is to use $\ell/s\to29/9+23\sqrt7/18$ in \eqref{region:profile-coefficients}. No curvature zero is available between $\rho_0$ and $\rho_c$.

At $r=1$, the roots and coefficients are
\begin{equation}\label{region:endpoint-one}
 s=\frac{-11\pm\sqrt{33}}{44},\qquad
 H_s=\frac{11s+1}{6s},\qquad M_+=M_-=\frac{22s+1}{12s}.
\end{equation}
Both roots lie in $(-2/5,-1/10)$, and all three coefficients are positive. Continuity and the absence of other curvature zeros give the claimed signs of $H_s$ on each interval.

The last two resultants allow mean zeros only at $\rho_0$. They are excluded there for the nonzero root by \eqref{region:zero-artifact}. The steep branch is continuous through that point, so its mean eigenvalues stay positive by \eqref{region:endpoint-zero}. Each portion of the shallow branch has positive eigenvalues by continuation from $r=0$ or $r=1$. This proves all classification claims and nonsingularity statements in Theorem~\ref{thm:region-classification}.

\subsection{The critical point and forecast correction}\label{app:region-critical}
Exact substitution at $(s_c,\rho_c)$ gives \eqref{region:critical-means}, $\tau_s=1$, and $F_s=-\sqrt2/12$. The simple-root identity \eqref{region:critical-polynomial-derivative} makes the shallow root analytic near the boundary. With $\Psi=sH_s+A_s$, implicit differentiation gives
\begin{equation}\label{region:kappa-proof}
 \frac{d}{d\rho}H_{s_{\rm sh}(\rho)}
 =\partial_\rho H_s-\partial_sH_s\frac{\partial_\rho\Psi}{\partial_s\Psi}.
\end{equation}
At the critical pair this equals $(856+704\sqrt2)/577$. Analyticity gives the remainder in \eqref{region:curvature-asymptotic}.

A sole input correction $\delta_0$ changes the profiled cost by $-\delta_0(\theta_i+a)$. Minimizing $H_s(a-a_i^*)^2/2-\delta_0(a-a_i^*)$ for $H_s>0$ gives \eqref{region:current-error}. At $H_s=0$, the uncorrected objective is constant. The admissible orders $a_i^*+n\delta_0$, followed by optimal continuations, then give reductions $n\delta_0^2$, unbounded for $\delta_0\ne0$. With a random initial public state, the reductions are $n\E\delta_0^2$ when this second moment is positive and finite.

A common increase in $\alpha_0$ changes both right-hand sides of \eqref{region:means} equally. The mean response is $1/M_+$, finite at the boundary, where the recalculated equilibrium remains non-strict. Divergent unilateral corrections and zero curvature therefore do not establish nonexistence of other equilibria.

Replacing $r_s$ by $\ell+g\rho_c$ in $H_s$, with all primitive coefficients fixed, gives \eqref{region:physical-diagnostic}. This removes only the inference derivative and asserts no alternative information structure or equilibrium.

\subsection{Perturbing the cost ratios}\label{app:region-perturbation}
Near the reference pair, the coefficients are analytic with $s\ne0$ and $h\pm c>0$, including an ambient neighborhood allowing slightly negative $\phi_0$ for the implicit function theorem. The normalized Jacobian of $(\Psi,H_s)$ with respect to $(s,\rho)$ is
\begin{equation}\label{region:critical-jacobian}
 \mathcal J=
 \begin{pmatrix}
 -(3781+2655\sqrt2)/168 & (177-438\sqrt2)/98\\
 -(5787+4091\sqrt2)/84 & -5-4\sqrt2
 \end{pmatrix},\qquad
 \det\mathcal J=-\frac{1511+1069\sqrt2}{21}\ne0.
\end{equation}
The implicit function theorem gives unique local smooth functions $s_c(\mathbf q),\rho_c(\mathbf q)$. Continuity preserves nonzero separation, interior retention, and positive mean eigenvalues. Also $\partial_s\Psi\ne0$, so the stationary slope is a smooth function of $(\rho,\mathbf q)$ near the critical surface. Along it, the curvature derivative is
$\det D_{(s,\rho)}(\Psi,H_s)/\partial_s\Psi$.
This is positive at $\mathbf q^0$ and remains positive nearby. It gives the signs and expansion in \eqref{region:perturbed-asymptotic} after restoring the factor $\lambda$.

Differentiating $(\Psi,H_s)=0$ with respect to the four independent cost ratios, using \eqref{region:critical-jacobian}, yields \eqref{region:surface-derivatives}. In the redundant primitive coordinates, derivatives with respect to $L/\lambda$ and $\phi_1/\lambda$ coincide because both change $v/\lambda$. The economically admissible intersection of the neighborhood includes $\phi_0>0$ and $\phi_1>0$, and thus proves the stated failure of small penalties to provide a uniform curvature margin.

The normalized steep root is simple on $[0,1]$. Compactness gives uniform margins for its nonzero slope, positive curvature, and positive mean eigenvalues. Local implicit-function neighborhoods therefore preserve the steep branch under sufficiently small cost perturbations, proving Theorem~\ref{thm:region-persistence}. A strict equilibrium consequently persists beside the non-strict or negative-curvature shallow profile.

\input{sections/cost_mechanism_proof}

\subsection{The zero-uncertainty comparison}\label{app:region-variance}
At full retention, \eqref{region:endpoint-one} gives $c_i=1/M_+$. Substituting the two roots yields \eqref{region:variance-limit}. The centered part of the first order is $s\varepsilon Z_i$, which tends to zero in $L^2$.

With both initial inventories known to be zero, the unique last-date equilibrium gives $u_{i,1}=-2a_i/3-a_j/6$ at every first-order pair. First orders cannot change beliefs about these known holdings. Substitution into the original cost and optimization of the deviator's continuation give derivative $11a_i/6-1$, with curvature $11/6>0$ independent of $a_j$. Each trader's unique full-information first order is therefore $6/11$, establishing the stated discontinuity.

Gaussian conditioning gives \eqref{region:noise-ratio}, with limit $1/s$ as $\nu\downarrow0$ at fixed $\sigma>0$, and zero as $\sigma\downarrow0$ at fixed $\nu>0$. These iterated limits concern the inference coefficient, not equilibria under noisy observation or posterior levels, which may both converge to the known type.

%% file: sections/cost_mechanism_proof.tex
\subsection{A reduced critical equation}\label{app:cost-mechanism}
Since $r_s=r_p+z$, one has $\tau_s=\tau_p+cz/h$. Expanding the curvature proves \eqref{mechanism:curvature-decomposition}. Its derivative in $z$ is $2\{\lambda(1/2-\rho)-c\tau_p\}-2c^2z/h$, which is strictly negative under the stated restrictions.

At a critical pair, $A_s=H_s=0$. Eliminating $f_s$ gives
\begin{equation}\label{mechanism:critical-quadratic}
 h\tau_s^2-2d\tau_s+v+\phi_0-\eta_0=0.
\end{equation}
For $b=1-\rho\ne0$, set
$\mathcal A=2b\phi_0+\lambda(1-\rho^2)$ and
$\mathcal B=(2\rho-1)\eta_1+2\lambda b\rho$.
Substitute $r_s=(h\tau_s-d)/(\lambda b)-\rho$ into $A_s$ to obtain
$2bA_s=v+\mathcal A-\tau_s(v+\mathcal B)$.
Thus the local critical equation is
\begin{equation}\label{mechanism:critical-scalar}
 h(v+\mathcal A)^2-2d(v+\mathcal A)(v+\mathcal B)
 +(v+\phi_0-\eta_0)(v+\mathcal B)^2=0.
\end{equation}
Recover $\tau_s=(v+\mathcal A)/(v+\mathcal B)$, then $r_s=(h\tau_s-d)/(\lambda b)-\rho$ and $s$ from \eqref{mechanism:balanced-slope}. At the reference pair $v+\mathcal B>0$ and all remaining denominators are nonzero, hence also locally.

On $\eta_0=\eta_1+\phi_0$, equation \eqref{mechanism:critical-quadratic} has root $\tau_s=1$, with derivative $2(h-d)>0$ there. The second critical identity reduces to
$2(1-\rho)\phi_0+\lambda(1-\rho)^2-(2\rho-1)\eta_1=0$.
Its root near $2-\sqrt2$ is \eqref{mechanism:balanced-threshold}. Reconstruction and Theorem~\ref{thm:region-persistence} identify the unique local critical pair. Continuity preserves the slope, denominator, and mean-eigenvalue conditions, proving Proposition~\ref{prop:balanced-threshold}. Differentiating \eqref{mechanism:critical-scalar} at $\lambda=\eta_0=\eta_1=1$, $\phi_0=0$, $\rho=2-\sqrt2$, with $v$ near $2$, gives $\partial\rho_c/\partial\phi_0=(v+3)/8$ and the stated mixed derivative.

%% file: sections/noisy_execution_appendix.tex
\section{Gaussian executed orders}\label{app:noisy-execution}

We prove Proposition~\ref{prop:noisy-local} by reducing the original costs under private continuation information. Condition on $\F_0$. The inventories are independent $N(m_i,\sigma_\theta^2)$ variables with $\sigma_\theta>0$, independent of exogenous public news. Intended orders $b_i$ precede independent shocks $Z_i\sim N(0,\sigma_z^2)$ with $\sigma_z>0$, and $a_i=b_i+Z_i$ is executed. The shocks are independent of inventories and public news and retain this law under every deviation. Both $a_i$ are public before the second decision. Trader $i$ retains $\theta_i$, $b_i$, and its own randomization, so it also observes $Z_i$. There is no further rival-inventory signal. Set $u_{i,0}=a_i$ in \eqref{eq:dynamics}--\eqref{eq:terminal}, with two traders, zero initial pressure, and zero outside orders and pressure innovations.

\subsection{Conditional costs and verification}\label{app:noisy-verification}
For $b_i^*=c_i+s(\theta_i-m_i)$ and $\varepsilon=\sigma_z^2/\sigma_\theta^2>0$, Gaussian conditioning gives
\begin{equation}\label{noisy:posterior}
 K_{\rm n}=\frac{s}{s^2+\varepsilon},\qquad
 \bar\theta_i=m_i+K_{\rm n}(a_i-c_i),\qquad
 \operatorname{Var}(\theta_i\mid\F_0,a_i)
 =\frac{\sigma_\theta^2\varepsilon}{s^2+\varepsilon}.
\end{equation}
Write $x_i=\theta_i+a_i$ and $\bar x_i=\bar\theta_i+a_i$. Independence gives the same rival posterior conditional on trader $i$'s entire private history. The public density of $(a_1,a_2)$ is everywhere positive. Thus \eqref{noisy:posterior} supplies a continuous Bayes rule at every public order pair. Pressure $Y=\rho\lambda(a_1+a_2)$ adds no information beyond the executed orders.

Use $c,h,d,k,\ell,g,\beta$ from \eqref{region:last-coefficients}, writing $b_\rho=1-\rho$ for the coefficient denoted $b$ there. The public mean and private last orders are
\begin{equation}\label{noisy:continuation}
 \bar u_i=k\bar x_i+\ell\bar x_j+gY+\beta\alpha_1,
 \qquad u_i^*=\bar u_i-\frac dh(x_i-\bar x_i).
\end{equation}
To derive this formula, take conditional expectations of the original second-stage and liquidation costs before minimizing. The rival's inventory and order enter linearly. Against its retained strategy, their conditional means are $\bar x_j$ and $\bar u_j$, also after a unilateral deviation. Direct expansion gives
\begin{align}\label{noisy:last-cost}
 \E[L_{i,1}+G_i\mid\mathcal I_{i,1}]
 &=\frac h2u_i^2+\overline{\mathfrak m}_i u_i
   +\frac{\phi_1+L+\lambda}{2}x_i^2+\overline{\mathfrak b}_i x_i,\nonumber\\
 \overline{\mathfrak m}_i&=dx_i+\lambda\bar x_j/2+c\bar u_j+b_\rho Y-\alpha_1,\nonumber\\
 \overline{\mathfrak b}_i&=\lambda\bar x_j/2+\lambda(1/2-\rho)\bar u_j-\rho Y-\alpha_1.
\end{align}
Here $\mathcal I_{i,1}$ includes the private history just specified. Since $h>0$, the unique best response is $u_i^{\rm br}=-\overline{\mathfrak m}_i/h$. Taking public means gives a linear system with diagonal $h$ and off-diagonal $c$, whose solution is \eqref{noisy:continuation}. The actual-holding adjustment remains necessary on path. No decision-dependent posterior-variance term is omitted in \eqref{noisy:last-cost}.

Holding the rival rule fixed, define
\begin{align}\label{noisy:profile-coefficients}
 r&=\ell(1+K_{\rm n})+g\rho\lambda,& f&=\lambda(1/2-\rho)r-\lambda\rho^2,\nonumber\\
 \tau&=\{d+c(r+\rho)\}/h,& Q_0&=\phi_0+\phi_1+L+\lambda,\nonumber\\
 A_{\rm n}&=Q_0+f-\tau d,& H&=\eta_0+\lambda+Q_0+2f-h\tau^2.
\end{align}
Define $C,D,P,Q,R_m,F$ by \eqref{region:mean-coefficients}, replacing $\tau_s,A_s$ by $\tau,A_{\rm n}$ and $R_s$ by $R_m$. Thus the same formulas apply with the noisy posterior coefficient $K_{\rm n}$. The slope and means must solve
\begin{align}\label{noisy:stationarity}
 \Psi(s,\rho;\varepsilon)&=sH+A_{\rm n}=0,\nonumber\\
 (\eta_0+\lambda+P+R_m)c_i+(\lambda/2+Q+R_m)c_j
 &=\alpha_0-F\bar\alpha_1-Pm_i-Qm_j,
\end{align}
where $\bar\alpha_1=\E[\alpha_1\mid\F_0]$. The mean eigenvalues are
$M_+=\eta_0+3\lambda/2+P+Q+2R_m$ and $M_-=\eta_0+\lambda/2+P-Q$.

For completeness, completing the last-order square in \eqref{noisy:last-cost} leaves the initial objective
\begin{equation}\label{noisy:profile-cost}
 \frac{\eta_0+\lambda}{2}a_i^2+\frac\lambda2a_i a_j-\alpha_0x_i
 +\frac{Q_0}{2}x_i^2+\overline{\mathfrak b}_i x_i-\frac{\overline{\mathfrak m}_i^2}{2h}.
\end{equation}
Its derivatives satisfy $\partial_{a_i}\bar u_j=r$, $\partial_{a_i}\overline{\mathfrak b}_i=f$, and $\partial_{a_i}\overline{\mathfrak m}_i=h\tau$. Differentiating \eqref{noisy:profile-cost} gives
\begin{equation}\label{noisy:profile-gradient}
 Ha_i+A_{\rm n}\theta_i+(\lambda/2+R_m)a_j+Q\bar x_j
 +C\ell(m_i-K_{\rm n}c_i)+F\alpha_1-\alpha_0.
\end{equation}
Averaging over $a_i=b_i+Z_i$ adds the constant $H\sigma_z^2/2$ to the quadratic in $b_i$. Taking expectations in \eqref{noisy:profile-gradient}, using
$H-C\ell K_{\rm n}=\eta_0+\lambda+P+R_m$, yields \eqref{noisy:stationarity}. In particular, the posterior coefficient and the intended slope must be solved together.

If $H\geq0$ and $M_+M_-\ne0$, completion of both squares gives, for every admissible deviation,
\begin{equation}\label{noisy:verification-gap}
 J_i(b_i,u_i)-J_i(b_i^*,u_i^*)
 =\E\!\left[\frac H2(b_i-b_i^*)^2
 +\frac h2(u_i-u_i^{\rm br})^2\,\middle|\,\F_0,\theta_i\right].
\end{equation}
The continuation $u_i^{\rm br}$ is evaluated at the deviating history. Independent private randomization is handled by conditioning and averaging. All costs are integrable by Cauchy--Schwarz for square-integrable orders and public inputs. Candidate means and continuations are affine in such inputs, so they are admissible. Bayes consistency and optimality at private histories, together with \eqref{noisy:verification-gap}, verify perfect Bayesian equilibrium. Both choices are strict when $H>0$. At $H=0$, \eqref{noisy:stationarity} forces $A_{\rm n}=0$ and the optimized initial objective is constant. A negative-curvature root is not an equilibrium.

\subsection{The local boundary and the larger-noise exclusion}\label{app:noisy-boundary}
Under \eqref{region:normalization}, let $(s_c,\rho_c)$ be \eqref{region:critical-values}. The coefficients in \eqref{noisy:profile-coefficients} depend on $(s,\varepsilon)$ only through $K_{\rm n}$. Setting $K_{\rm n}=1/s_c$ therefore preserves $A_{\rm n}=H=0$. The critical slope continuous from $s_c$ is
\begin{equation}\label{noisy:critical-slope}
 s_c(\varepsilon)=\frac{s_c-\sqrt{s_c^2-4\varepsilon}}2,
 \qquad 0\leq\varepsilon\leq\varepsilon_*:=s_c^2/4.
\end{equation}
At this pair, $\tau=1$, $F=-\sqrt2/12$, and the mean eigenvalues equal \eqref{region:critical-means}.

The coefficients are analytic near $(s_c,\rho_c,0)$. There, $\partial_s\Psi=-(3781+2655\sqrt2)/168\ne0$, and the Jacobian \eqref{region:critical-jacobian} is nonsingular. The implicit function theorem gives a local stationary slope $s(\rho,\varepsilon)$. Its curvature derivative at the critical point is
$\det D_{(s,\rho)}(\Psi,H)/\partial_s\Psi$, which equals $(856+704\sqrt2)/577>0$ at zero noise. Continuity preserves this sign and $M_\pm>0$ for sufficiently small $\varepsilon$. Equation~\eqref{noisy:verification-gap} then gives strict equilibria for nearby $\rho>\rho_c$ and a non-strict equilibrium at $\rho_c$. The steep root at zero noise is simple and has positive curvature and mean eigenvalues, so its nearby strict equilibrium also persists. Equation~\eqref{noisy:posterior} gives positive residual inventory variance at the second decision. This proves Proposition~\ref{prop:noisy-local}.

The algebraic interval in \eqref{noisy:critical-slope} is larger than the neighborhood asserted by this local proof. The roots merge at $\varepsilon_*$, and the endpoint and the other root require a separate branch analysis. A useful exclusion does hold for all larger noise levels. Solving $A_{\rm n}=0$ for $K_{\rm n}$ and substituting gives
\begin{equation}\label{noisy:exclusion}
 H\big|_{A_{\rm n}=0}=
 -\frac{(\rho^2-4\rho+2)(2\rho^3-3\rho^2-10\rho+14)}
 {(2\rho^2-4\rho-1)^2}.
\end{equation}
The exceptional point $\rho_0=(3-\sqrt7)/2$ has $A_{\rm n}=(13+11\sqrt7)/36>0$ for every $K_{\rm n}$. Elsewhere the denominator is nonzero on $[0,1]$, and the cubic factor decreases to $3$. Hence $A_{\rm n}=H=0$ requires $\rho=\rho_c$ and $K_{\rm n}=1/s_c$. Since $|K_{\rm n}|\leq1/(2\sqrt\varepsilon)$, no stationary common-slope profile has $H=0$ when $\varepsilon>\varepsilon_*$. This exclusion neither classifies all equilibria nor supplies a uniform positive curvature bound.

\subsection{Forecast corrections and noise units}\label{app:noisy-corrections}
Retain the rival strategy and posterior rule and change only $\alpha_0$ by $\delta$. For $H>0$, the optimal intended correction and gain are $\delta/H$ and $\delta^2/(2H)$. Under $|\Delta b_i|\leq B$, the gain is the same scalar quantity $G_B(-\delta,H)$ in \eqref{eq:bounded_gain}. The cap restricts the intended correction, not the Gaussian executed order. For each fixed sufficiently small positive $\varepsilon$, the verified local branch has $H\downarrow0$, so its sharp supremum is $B|\delta|$.

Let $p\in(0,1)$, $q\ne0$, and $\delta_n=q(p-\widehat p_n)$, where $\widehat p_n$ uses $n$ independent Bernoulli draws, independent of inventories and execution shocks. Keep the later forecast and its conditional mean exact. The scalar proof in \suppsection~\ref{bounded:proofs} applies unchanged. At fixed $H>0$ and uniformly along the local branch, respectively,
\begin{equation}\label{noisy:sampling-rates}
 \E G_B(-\delta_n,H)\sim\frac{q^2p(1-p)}{2Hn},\qquad
 \sup_{\rho\text{ on the local branch}}\E G_B(-\delta_n,H)
 \sim B|q|\sqrt{\frac{2p(1-p)}{\pi n}}.
\end{equation}
A separately established restriction $H\geq\gamma>0$ restores a uniform quadratic bound. Failure to attain zero curvature alone is insufficient.

Two interpretable noise measures are
\begin{equation}\label{noisy:noise-units}
 \zeta=\frac{\sigma_z}{|s|\sigma_\theta}=\frac{\sqrt\varepsilon}{|s|},
 \qquad v_{\rm post}=\frac{\operatorname{Var}(\theta_i\mid a_i,\F_0)}{\sigma_\theta^2}
 =\frac{\varepsilon}{s^2+\varepsilon}=\frac{\zeta^2}{1+\zeta^2}.
\end{equation}
Both use the solved equilibrium slope. The algebraic limit is $\sigma_z/\sigma_\theta\leq |s_c|/2\approx0.01070$. At the critical points with $\varepsilon/\varepsilon_*=0.02$ and $0.10$, $\zeta$ is $0.0711$ and $0.1623$, and $v_{\rm post}$ is $0.00503$ and $0.02566$. These are sensitivity parameters, not estimates from flows or returns.

Figure~\ref{fig:noisy-execution} solves the joint equation at $65$-digit precision for $483$ strict profiles, with $\varepsilon/\varepsilon_*=0,0.02,0.10$ and $10^{-7}\leq\rho-\rho_c\leq0.02$. Every point satisfies $H>0$ and $M_\pm>0$. Maximum scaled slope and mean residuals are below $7\times10^{-65}$ and $3\times10^{-66}$. The full critical locus is labeled separately as algebraic candidates.

%% file: sections/certificate_appendix.tex
\section{Proof of the forecast certificate}\label{app:certificate}
Fix the initial public history and a verified separating assessment with $H_s>0$. Let $a$ be trader $i$'s trial first order, $\theta$ its type, and $a_j$ its rival's prescribed first order. The approximate first-order centers are $\widetilde c_i,\widetilde c_j$. At date 1, put
\[
 x=\theta+a,\quad z=\theta_j+a_j,\quad
 \widehat x=m_i+(a-\widetilde c_i)/s+a,\quad
 Y=\rho\lambda(a+a_j),\quad
 v_j=kz+\ell\widehat x+gY+\beta\widetilde\alpha_1.
\]
The rival follows its prescribed first order, so its own inferred inventory equals $z$. Its continuation $v_j$ changes with $a$ at rate $r_s$.

From \eqref{eq:stage} and \eqref{eq:terminal}, the remaining cost as a function of the trader's last order $u$ is
\begin{align}\label{certapp:last_cost}
 &\frac h2u^2+\mathfrak m u+\frac{\phi_1+L+\lambda}{2}x^2+\mathfrak b x,\nonumber\\*
 \mathfrak m&=dx+\frac\lambda2z+cv_j+bY-\alpha_1,\nonumber\\*
 \mathfrak b&=\frac\lambda2z+\lambda(1/2-\rho)v_j-\rho Y-\alpha_1.
\end{align}
Replacing $\alpha_1$ by $\widetilde\alpha_1$ changes $\mathfrak m$ to $\widetilde{\mathfrak m}=\mathfrak m+\delta_1$. The prescribed own continuation is $-\widetilde{\mathfrak m}/h$ at every private history. Its excess cost over $-\mathfrak m/h$ is $\delta_1^2/(2h)$.

After optimizing $u$, the first-date objective is
\begin{equation}\label{certapp:initial_value}
 V_i(\theta,a)=\E\left[
 \frac{\eta_0+\lambda}{2}a^2+\frac\lambda2aa_j-\alpha_0x
 +\frac{Q_0}{2}x^2+\mathfrak b x-\frac{\mathfrak m^2}{2h}
 \,\middle|\,\F_0,\theta_i=\theta\right].
\end{equation}
Using $\partial_a v_j=r_s$, $\partial_a \mathfrak b=f_s$, and $\partial_a \mathfrak m=h\tau_s$ gives
\begin{align}\label{certapp:initial_gradient}
 \partial_a V_i=\E\bigl[
 & (\eta_0+\lambda)a+\lambda a_j/2-\alpha_0+A_sx
 +\lambda(1-\tau_s)z/2\nonumber\\
 &+C_sv_j+D_sY+(\tau_s-1)\alpha_1
 \mid\F_0,\theta_i=\theta\bigr].
\end{align}
Its curvature is $H_s$. At $a=\widetilde a_i$, this derivative is zero in the surrogate mean calculation. The inventory prior and prescribed first orders agree in the maintained and surrogate calculations. The only later public term in $v_j$ is $\beta\widetilde\alpha_1$. Subtracting the surrogate derivative therefore leaves
\begin{align*}
 -\delta_0
 &+C_s\beta\{\E[\widetilde\alpha_1\mid\F_0]-\widetilde{\bar\alpha}_1\}
 +(\tau_s-1)\{\E[\alpha_1\mid\F_0]-\widetilde{\bar\alpha}_1\}\\
 &=-\delta_0+(\tau_s-1)\E[\delta_1\mid\F_0]+F_s\omega=e_0.
\end{align*}
A second square completion gives a first-date gain of $e_0^2/(2H_s)$. The prescribed profile also incurs the expected last-date loss $\E[\delta_1^2\mid\F_0]/(2h)$. Public forecasts are independent of types and unaffected by actions, so this expectation is the same for every trial first order. Adding the two terms proves Theorem~\ref{cert:two_date}. Positive curvature gives global optimality. Conditional Jensen's inequality controls maintained conditional expectations. The separate assumption $\widetilde{\bar\alpha}_1\in L^2(\F_0)$ controls the surrogate mean, so the approximate centers and corrected strategies are square-integrable as well. Conditioning on independent private randomization and then averaging covers randomized deviations.

The Gram representation in \eqref{cert:gram} follows by expanding the squares. For any vector $z$,
\[
 z^{\mathsf T}Gz=\frac{(\sum_fz_fe_0^f)^2}{2H_s}
 +\frac{\E[(\sum_fz_f\delta_1^f)^2\mid\F_0]}{2h}\geq0.
\]
The null space requires a zero first residual and an almost-surely zero later coefficient error. Expanding the two-date deterministic case gives \eqref{cert:two_error_matrix}. The triangle inequality gives \eqref{cert:uniform} under its explicitly stated curvature margin.

For a more general observation game, a performance-difference identity still requires the true unilateral best-response continuation value at every private history. Neither that identity nor a common-filter calculation supplies the value, a sufficient private state, or an equilibrium. In particular, replacing the private information sets by one shared posterior does not extend the certificate proved here.

%% file: sections/accuracy_appendix.tex
\section{Accuracy guarantees and limited corrections}\label{app:accuracy}
\subsection{A finite-simulation probability guarantee}
Let $p_j$ be the probability of a fixed event in public state $j$, for $j=1,\ldots,J$. If the event is revealed before the second decision and $\alpha_0=q_{0j}p_j$, $\alpha_1=q_{1j}I$, a stored simulated frequency $\widehat p_j$ gives
\begin{equation}\label{accuracy:revealed}
 e_{0j}=(F_sq_{1j}-q_{0j})(p_j-\widehat p_j),\qquad
 \Reg_i(j)=\frac{(F_sq_{1j}-q_{0j})^2}{2H_s}(p_j-\widehat p_j)^2.
\end{equation}
The shared probability error enters the current forecast and the conditional mean together. The realized later coefficient is exact. If the posterior instead remains unchanged and unrevealed through both decisions, the loss coefficient is the bracketed term in \eqref{comp:mixed-weight}.

Write either loss as $\Lambda_j(p_j-\widehat p_j)^2$. For independent Bernoulli production draws with fixed counts $n_j\geq1$, the inequality of Hoeffding~\cite{hoeffding1963} and a union bound give, simultaneously over the $J$ states with probability at least $1-\zeta$,
\begin{equation}\label{accuracy:probability}
 \Reg_i(j)\leq\frac{\Lambda_j}{2n_j}\log\frac{2J}{\zeta}.
\end{equation}
For \eqref{accuracy:revealed}, its right side is
$(F_sq_{1j}-q_{0j})^2\log(2J/\zeta)/(4H_sn_j)$.
An independent pilot may choose the production counts. Conditional on that pilot, the same argument applies, so the unconditional guarantee also holds. Reusing adaptively stopped production observations requires a different concentration argument. These bounds hold within the maintained game and require the curvature margin of \eqref{cert:uniform} for a uniform claim over parameter scenarios.

\subsection{Posterior closure and allocation}
For a coherent posterior $p_t=\E[I\mid\F_t]$, the tower property gives $\E[p_1\mid\F_0]=p_0$. If $\alpha_1=q_1p_1$ with deterministic $q_1$, then $\bar\alpha_1=q_1p_0$. Once $p_0$ is computed, a second conditional simulation is unnecessary. Nonlinear coefficients, such as $q_1p_1^2$, may require another moment. This closure concerns exogenous public information. It is not a separation principle for private inventory beliefs.

For independent unbiased production estimates, the expected loss is $\sum_jw_j/n_j$. For $w_j>0$, draw costs $c_j>0$, and a continuous production budget $M>0$, minimizing over real counts $n_j>0$ without lower bounds gives
\begin{equation}\label{accuracy:cost_allocation}
 n_j^*=\frac{M\sqrt{w_j/c_j}}{\sum_k\sqrt{w_kc_k}},\qquad
 \min_{\sum_jc_jn_j=M}\sum_j\frac{w_j}{n_j}
 =\frac{(\sum_j\sqrt{w_jc_j})^2}{M}.
\end{equation}
For unit costs and integer counts above stated integer minima, every additional draw reduces loss by $w_j/[n_j(n_j+1)]$. These reductions decrease with the count. Selecting the largest available reduction at each step is optimal by an exchange argument. This exact integer rule does not extend to unequal draw costs without further optimization. Estimated pilot weights select a feasible allocation but need not achieve the known-weight optimum. Their cost is deducted before production.

\input{sections/bounded_proofs}

\subsection{A correction under uncertain residual and curvature}
A local safeguard can also accommodate explicitly bounded errors in the profiled objective. Suppose $|e-\widehat e|\leq\epsilon_e$ and $0\leq H\leq H_+$, with $H_+>0$, under the true continuation problem and fixed rival rules. Set $z=(|\widehat e|-\epsilon_e)_+$ and $d_*=\min\{B,z/H_+\}$. Then $\Delta=-\operatorname{sgn}(\widehat e)d_*$ guarantees a profiled gain of at least $zd_*-H_+d_*^2/2\geq0$. Indeed, the worst-case gain for a fixed correction is $-\widehat e\Delta-\epsilon_e|\Delta|-H_+\Delta^2/2$, whose maximizer is the displayed correction. The residual and curvature bounds require independent justification. Changing economic primitives while retaining the old forecast-loss weights does not establish them.

%% file: sections/bounded_proofs.tex
\subsection{Finite corrections and sampling rates}\label{bounded:proofs}
After optimizing the last order, the cost change is $e_0\Delta+H_s\Delta^2/2$. Minimizing over $[-B,B]$ proves \eqref{eq:bounded_regret}. For a current error alone and $H>0$, writing $d_B=\min\{|\delta|/H,B\}$ gives
\[
 G_B(-\delta,H)=|\delta|d_B-Hd_B^2/2
 =\begin{cases}
 \delta^2/(2H),&|\delta|\leq HB,\\
 B|\delta|-HB^2/2,&|\delta|>HB.
 \end{cases}
\]
It is nonincreasing in $H$, bounded by $B|\delta|$, and converges to that bound as $H\downarrow0$. This proves \eqref{bounded:sharp}. Dividing by $\delta^2$ rules out a uniform quadratic constant.

For the binomial error, the same domination gives the exact supremum in \eqref{bounded:uniform-rate}. Cauchy--Schwarz gives its bound. The variables $\sqrt n(\widehat p_n-p)$ converge in distribution to $N(0,p(1-p))$ and have the same bounded second moment. Uniform integrability therefore gives \eqref{bounded:uniform-asymptotic}. At fixed $H$, the difference from the unrestricted quadratic gain is zero unless $|\delta_n|>HB$, and is at most $q^2/(2H)$ otherwise. Hoeffding's inequality bounds that event by $2\exp\{-2n(HB/|q|)^2\}$. Since $\E\delta_n^2=q^2p(1-p)/n$, this proves \eqref{bounded:pointwise-rate}. Differentiating the strictly convex objective $\sum_j\mathfrak a_jn_j^{-1/2}$ under its budget constraint proves \eqref{bounded:allocation}.

The finite-binomial comparison has four states with $p=(0.10,0.35,0.60,0.85)$. Their weights are $\pi=(0.10,0.20,0.30,0.40)$, caps are $B=(0.25,0.50,0.75,1)$, and loadings are $q=(1,-1.5,0.7,1.2)$. All probabilities are known, and every state receives at least one production draw. The exact worst-branch loss at integer counts is $\sum_j\pi_jB_j|q_j|\E|p_j-\widehat p_{j,n_j}|$. The integer bound optimum minimizes the Jensen envelope using its decreasing marginal reductions. The finite-binomial optimum instead uses a dynamic program over every feasible count, without assuming discrete convexity. At total budget $M=128$ the results are
\begin{center}\small
 \input{results/bounded/allocation_table}
\end{center}
The calculations use full binomial probabilities. The identity
$\E|\widehat p_n-p|=2p(1-p)\Pr\{\operatorname{Bin}(n-1,p)=\lfloor np\rfloor\}$
follows by splitting the first binomial moment at $np$. This expression evaluates the allocation objective directly. The bound optimum and the finite-binomial optimum solve distinct objectives.

%% file: results/bounded/allocation_table.tex
\begin{tabular}{lcrr}
\toprule
Allocation & Counts & Exact loss & Loss/oracle\\
\midrule
Uniform & $(32,32,32,32)$ & 0.046304 & 1.1248\\
Bound optimum & $(7,32,33,56)$ & 0.041638 & 1.0115\\
Finite-binomial optimum & $(9,29,30,60)$ & 0.041165 & 1.0000\\
\bottomrule
\end{tabular}

%% file: sections/computation_appendix.tex
\section{Simulation allocation and direct cost checks}\label{app:allocation-replication}
The design has twelve equally weighted capitalization-rank states. Six have $(a_j,b_j)=(1,0)$ and six have $(0,1)$, each group with candidate gaps $(-1.2,-0.75,-0.3,0.15,0.6,1.05)$. The Gaussian variables represent log capitalizations, so exponentiation preserves ranks. In state $j$, the candidate has mean equal to the gap and standard deviation $0.7$. Rival $k\in\{0,\ldots,23\}$ has mean $-0.6+1.2k/23$, standard deviation $0.6+0.4k/23$, and eligibility probability $0.65+0.15\{1+\cos(2\pi k/24)\}$. All draws are independent. Inclusion occurs when at most nine eligible rivals exceed the candidate. These inputs are constructed, not estimated from MSCI.

Conditional on candidate capitalization, Poisson-binomial recursion gives inclusion probability. Gauss--Hermite integration over the candidate changes the result by at most $9.1\times10^{-13}$ between $128$ and $256$ nodes. The probabilities range from $0.0636$ to $0.9310$. This reference permits simulation assessment without claiming Monte Carlo is preferable to quadrature.

Each pilot uses $32$ draws per state and estimates $p_j$ by $(S_j+1/2)/33$. The probability-based rule weights $\pi_j\widehat p_j(1-\widehat p_j)$. The cost-weighted rule multiplies this by the bracket in \eqref{comp:mixed-weight}. All $384$ pilot draws are discarded from production and charged to total budget $M_{\rm tot}$. Each state receives at least $\max\{1,\lfloor0.1(M_{\rm tot}-384)/12\rfloor\}$ production draws. The production budget is $M=M_{\rm tot}-384$. Successive marginal reductions $w_j/[n_j(n_j+1)]$ then give the integer optimum for the estimated weights. The oracle uses true weights, at least one draw per state, and no pilot. Uniform sampling also uses the entire budget for production.

Each assessment and budget uses $2{,}000$ independent pilots. Feasible rules share a pilot and use separate production draws. Binomial counts reproduce the distribution of independent rank indicators exactly. Conditional expected production loss is $\sum_jw_j/n_j$, evaluated with the true weights. Table~\ref{tab:allocation-pilots} includes pilot overhead and allocation-estimation error.
\begin{table}[t]
 \centering
 \caption{Mean expected production loss relative to uniform sampling at equal total budgets, across $2{,}000$ pilots. Feasible rules spend $384$ draws before production. The oracle uses true weights without a pilot.}
 \label{tab:allocation-pilots}
 \input{results/mixed_allocation_table.tex}
\end{table}

At $6{,}144$ draws, the cost-weighted ratios have Monte Carlo standard errors $0.00043$, $0.00045$, and $0.00033$ for steep full retention, shallow full retention, and shallow $\rho=0.6$. Their central $80\%$ ranges are $[0.990,1.033]$, $[0.911,0.954]$, and $[0.611,0.644]$. Conditional expected loss beats uniform in $43.15\%$, $99.4\%$, and $100\%$ of pilots. Against independent uniform production samples, realized-loss win frequencies are $47.75\%$, $54.75\%$, and $67.5\%$. These frequencies are not samplewise guarantees.

Across tested budgets $480$, $768$, $1{,}536$, $3{,}072$, $6{,}144$, and $12{,}288$, the first mean improvements occur at $12{,}288$, $3{,}072$, and $1{,}536$, respectively. This grid does not locate exact break-even budgets. Twenty full-rank timing trials at budget $6{,}144$ give median times $4.62$, $5.11$, and $4.90$ milliseconds for uniform, probability-pilot, and cost-weighted sampling, including allocation costs. Neither pilot is faster here.

The direct-cost test uses shallow-branch distances $10^{-1}$, $3\times10^{-2}$, $10^{-2}$, $10^{-3}$, $10^{-4}$, $10^{-5}$, $10^{-6}$, and $10^{-8}$. Initial means are $(0.3,-0.2)$, own inventory is $0.4$, and the rival's inventory standard deviation is $0.7$. Future surrogate forecasts are $-0.3$ and $0.5$ with probabilities $0.4$ and $0.6$. Two inventory quadrature nodes match the required moments. Original-cost evaluations at last orders $-1,0,1$ identify the optimal continuation, and three further evaluations identify the initial quadratic without using the certificate to choose an order.

The $48$ cases cover current, later, conditional-law, and simultaneous errors of $0.01$, plus current errors of $0.001$ and $0.1$. At $85$-digit precision, unrestricted and bounded gains agree with their formulas to relative tolerance $10^{-55}$ under fixed rival rules.

%% file: results/mixed_allocation_table.tex
\begin{tabular}{llrrr}
\toprule
Assessment & Total draws & Probability pilot & Cost-weighted pilot & Oracle \\
\midrule
Full, steep & 480 & 4.818 & 4.755 & 0.919 \\
Full, steep & 1,536 & 1.286 & 1.262 & 0.919 \\
Full, steep & 6,144 & 1.029 & 1.009 & 0.919 \\
Full, shallow & 480 & 4.809 & 4.351 & 0.846 \\
Full, shallow & 1,536 & 1.285 & 1.161 & 0.846 \\
Full, shallow & 6,144 & 1.030 & 0.929 & 0.846 \\
$\rho=0.6$, shallow & 480 & 4.798 & 2.923 & 0.569 \\
$\rho=0.6$, shallow & 1,536 & 1.287 & 0.779 & 0.569 \\
$\rho=0.6$, shallow & 6,144 & 1.029 & 0.623 & 0.569 \\
\bottomrule
\end{tabular}

%% file: sections/identification_appendix.tex
\Needspace{6\baselineskip}
\section{Observation and quantity scale}\label{app:identification}
\begin{proposition}[Price-law scale equivalence]\label{prop:scale}
Consider the general game \eqref{eq:dynamics}--\eqref{eq:terminal}, with a chosen prior, information structure, and admissible strategies. Suppose no observed quantity in fixed external units, fixed structural cost coefficient, or quantity constraint rules out the following transformation. For $a_{\rm qty}>0$, set
\begin{align*}
 (\theta',x',u',v^{C\prime},m',\sigma_\theta')
   &=a_{\rm qty}(\theta,x,u,v^C,m,\sigma_\theta),\\
 (\lambda',\eta',\phi',\eta^{L\prime})
   &=a_{\rm qty}^{-1}(\lambda,\eta,\phi,\eta^L).
\end{align*}
Keep the benchmark process, $\rho$, $y_0$, and price innovations fixed, and push forward strategies, priors, beliefs, and the observation law under the quantity transformation, including any quantity-valued observation noise. The resulting game has the same pressure and execution-price law. Equilibria correspond bijectively and all conditional costs and unilateral gains are multiplied by $a_{\rm qty}$.
\end{proposition}

\begin{proof}
Since $\lambda' u'=\lambda u$ and $\lambda'v^{C\prime}=\lambda v^C$, induction in \eqref{eq:dynamics} gives $y_t'=y_t$. Individual temporary displacements are also unchanged because $\eta'u'=\eta u$. Substitution into \eqref{eq:stage} and \eqref{eq:terminal} gives $L_{i,t}'=a_{\rm qty}L_{i,t}$ and $G_i'=a_{\rm qty}G_i$ term by term. Multiplication by $a_{\rm qty}$ is an invertible measurable transformation of private types and observed orders, so the induced information sets are isomorphic and Bayes consistency is preserved. It maps each square-integrable unilateral strategy to a square-integrable strategy of the transformed game. Conditional cost comparisons are multiplied by the same positive constant, which preserves best responses and equilibrium.
\end{proof}

The proposition concerns the general family of games, not a numerical subfamily whose coefficients have already been fixed. It establishes one joint scale ambiguity and makes no assertion that every scale-free parameter is unidentified. Observed nonzero outside orders in fixed units, an externally known impact coefficient, or fixed quantity limits can break the transformation. Knowing an average daily volume merely specifies a unit and does not reveal private inventories in that unit.

The Gaussian executed-order extension in \suppsection~\ref{app:noisy-execution} respects this equivalence when execution shocks scale with quantities. Its dimensionless noise ratios are invariant. Observing pressure and executed orders still leaves rival inventory uncertainty because the intention and shock are not separately observed. A noisy report of a deterministic order would not have this property if another observation revealed the order exactly.

%% file: sections/empirical_appendix.tex
\section{MSCI baskets and forecast methods}\label{app:empirical}
\subsection{Flow-weighted sequential paths}\label{app:flow_fit}
The February 2025 basket uses US Standard review classifications. The other
baskets combine US Standard and Small Cap classifications. All include
continuing-member weight changes. Final signed flow estimates are
capped at \$500 million per stock and normalized to unit long and short
notionals. Constituents have complete returns over the plotted window.
Pre-event SPY beta hedges remain fixed. Twelve cycles in 2020--2022 supply
270 training targets. Fifteen evaluation windows from February
2023 through August 2026 supply \FlowCompletedTargets{} targets.

Normalize the hedged basket return as $Y_{e,t}=r_{e,t}/\widehat\sigma_e$. Cumulative paths are sums of these daily arithmetic basket returns. They are neither compounded wealth nor z-scores based on cumulative-horizon variance.
The fixed variance $\widehat\sigma_e^2$ uses common basket dates in
$[A_e-80,A_e-21]$ and includes constituent covariances. Suppress $e$ below.
In this empirical subsection, let $q_i^{\rm flow}$ denote capped signed dollar flow, distinct from the benchmark loadings $q_r$. Set $b_i=|q_i^{\rm flow}|/\sum_j|q_j^{\rm flow}|$ and $\mathbf b=(b_1,\ldots,b_N)^{\mathsf T}$.
Standardize $\log\max\{V_{i,t},1\}$ using its pre-event median and
$\max\{1.4826\,\mathrm{MAD}_i,0.1\}$, where $V_{i,t}$ is trading volume
and $\mathrm{MAD}_i$ is the median absolute deviation. Clip to $[-4,4]$
to obtain $z_{i,t}$, then set
\[
 s_{i,t}=\frac{b_i e^{0.65z_{i,t}}}{\sum_jb_j e^{0.65z_{j,t}}},
 \qquad \bar{\mathbf s}_t=\frac1{10}\sum_{u=t-10}^{t-1}\mathbf s_u.
\]
Here $\mathbf s_t=(s_{1,t},\ldots,s_{N,t})^{\mathsf T}$. With $D_{\rm KL}(p\Vert q)=\sum_i p_i\log(p_i/q_i)$, define
$P_t=D_{\rm KL}(\bar{\mathbf s}_t\Vert\mathbf b)$ and
$Q_t=10^{-1}\sum_{u=t-10}^{t-1}D_{\rm KL}(\mathbf s_u\Vert\bar{\mathbf s}_t)$.
For SPY-hedged stock return $r_{i,t}^{\perp}$ and its pre-event
standard deviation $\sigma_i$, let
\[
 d_t^{\rm vol}=\sum_i s_{i,t-1}
 \tanh\!\left(\frac{\operatorname{sgn}(q_i^{\rm flow})r_{i,t-1}^{\perp}}{\sigma_i}\right).
\]
With $N$ constituents and $I_t=\1\{t\le E\}$, the concentration input is
\[
 \mathbf x_t=(d_t^{\rm vol}/\log N)(P_tI_t,Q_tI_t,P_t(1-I_t),Q_t(1-I_t))^{\mathsf T}.
\]
The forecasting inputs for target session $t$ use observations through $t-1$. Date differences count trading
sessions. The event clock is
$\psi_t=(1,I_t,(t-A)I_t/(E-A),\1\{t=E\},e^{-(t-E)/4}(1-I_t))^{\mathsf T}$.
Standardize its nonconstant terms and the four concentration inputs by
their unweighted means and population standard deviations over the
270 training targets, then clip to $[-6,6]$. Denote the transformed
vectors by $\widetilde\psi_t,\widetilde{\mathbf x}_t$ and hold the transformations fixed.

For $c_t=\mathbf a^{\mathsf T}\widetilde\psi_t$, the phase-aware filter is
\[
 \mu_t^-=0.50\mu_{t-1}+\boldsymbol\gamma^{\mathsf T}\widetilde{\mathbf x}_t,
 \qquad f_t=c_t+\mu_t^-,
 \qquad \mu_t=\mu_t^-+0.35(Y_t-f_t).
\]
The latent filter sets $\boldsymbol\gamma=0$. Both start at zero before $A-10$, update
with eleven observed returns through $A$, and first score $A+1$.
With $n_e$ targets in cycle $e$ and $\omega_{e,t}=270/(12n_e)$, clock coefficients $\mathbf a=(a_0,\ldots,a_4)^{\mathsf T}$ minimize
$\sum_{e,t}\omega_{e,t}(Y_{e,t}-c_{e,t})^2+
1000(0.1a_0^2+\sum_{j=1}^4a_j^2)$.
Expanding validation starts with four cycles and selects the penalty from
$10,100,1000,10000$. Given the clock, $\boldsymbol\gamma\in\R^4$ minimizes the weighted squared
errors from the state recursion plus $1000\|\boldsymbol\gamma\|^2$. Only target sessions
are scored. All coefficients remain fixed during evaluation.

\begin{figure}[!htbp]
\centering
\includegraphics[width=\textwidth]{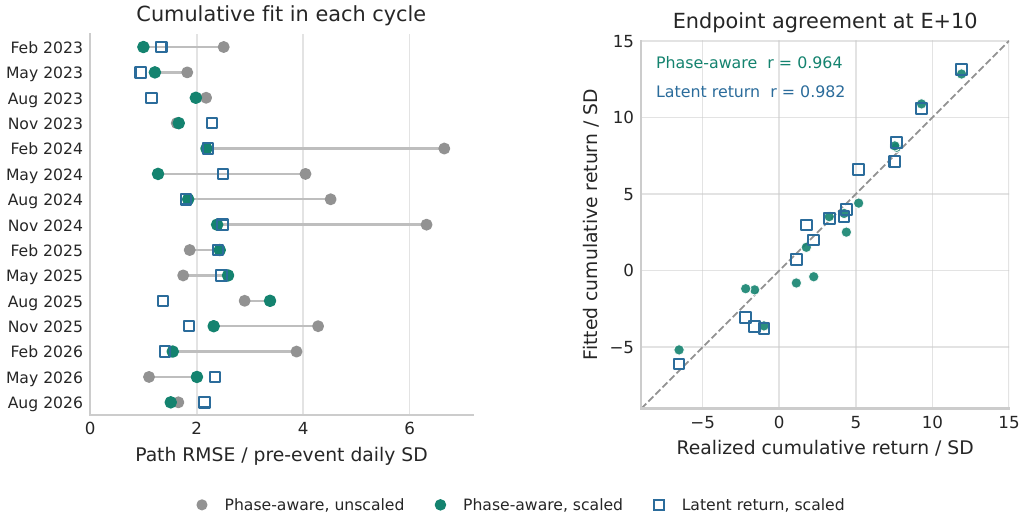}
\par\vspace{8pt}
\includegraphics[width=\textwidth]{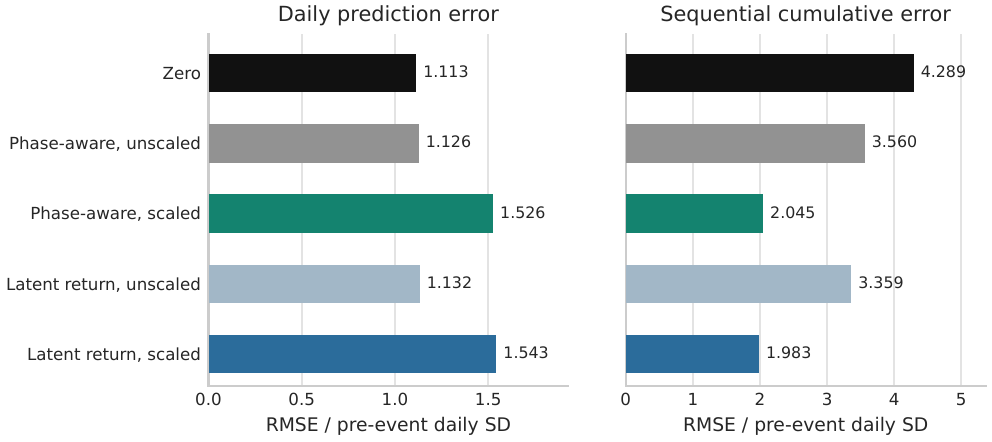}
\caption{Fit diagnostics for fifteen flow-weighted review
cycles. Upper panels show cycle path RMSE and fitted versus realized
returns at $E+10$, with equality marked by the dashed line. Lower panels
compare daily and path RMSE. Returns and forecasts use fixed pre-event
basket standard deviations, and squared errors use the corresponding
variances. Aggregate RMSE is the square root of mean cycle MSE.
Output multipliers use the 2020--2022 training sample.}
\label{fig:msci_flow_diagnostics}
\end{figure}

The output multiplier is
$g_m=\{\Var_w(Y)/\Var_w(f^m)\}^{1/2}$ for unscaled fitted training
predictions $f^m$, with $w_{e,t}=1/(|\mathcal T|n_e)$ for training set
$\mathcal T$. Both variances are centered at their own weighted means.
The fixed gains are $5.84401$ and $5.11263$. They scale outputs only.
State updates always use the unscaled prediction.
Figure~\ref{fig:msci_flow_diagnostics} compares cycle, daily, and path fit.

\subsection{Price-only basket returns and risk}
Let $R_{i,t}=P_{i,t}/P_{i,t-1}-1$ be the arithmetic closing-price return
on SPY trading dates. For its common pre-event observations $I_{e,i}$
with SPY over $[A_e-80,A_e-21]$, regression with an intercept gives
\[
 \widehat\beta_{e,i}
 =\frac{\sum_{t\in I_{e,i}}(R_{i,t}-\bar R_{e,i})
                   (R_{M,t}-\bar R_{M,e,i})}
        {\sum_{t\in I_{e,i}}(R_{M,t}-\bar R_{M,e,i})^2},
 \qquad
 r_{e,t}=\sum_iw_{e,i}(R_{i,t}-\widehat\beta_{e,i}R_{M,t}),
\]
where $M$ is SPY, $w_{e,i}=1/N_e^+$ for additions, and
$w_{e,i}=-1/N_e^-$ for deletions. The target does not subtract the
intercept. Eligibility requires at least fifty observations in $I_{e,i}$ and
eleven warmup returns from $A_e-9$ through $O_e=A_e+1$, all pre-origin.
Each review has at least two eligible pure additions and two eligible pure
deletions. Migrations are classified as reweights. Membership, weights,
and hedges remain fixed during evaluation.

Estimate the sample variance $s_e^2$ on at least thirty common complete
pre-event dates of the frozen hedged basket and set
$\widehat v_e=\max\{s_e^2,10^{-6}\}$. The floor does not bind.
A covariance sensitivity replaces $s_e^2$ by
$0.8s_e^2+0.2\sum_iw_{e,i}^2s_{e,i}^2$ and repeats fitting, where
$s_{e,i}^2$ is the hedged stock-return variance on the same dates.
Six May and November training reviews precede comprehensive quarterly
reviews in February 2023 \cite{msci2023qcir}. The historical price-only
comparison evaluates thirteen cycles from February 2023 through May
2026, a broader calendar than training.

\subsection{Chronological fitting and loss}
Let $k(e,t)\in\{0,1\}$ distinguish $t\leq E_e$ from $t>E_e$ and set
$\omega_{e,t}=1/(|\mathcal T|n_e)$ for training set $\mathcal T$ and
$n_e$ targets. The phase clock minimizes
$\sum_{e,t}\omega_{e,t}(Y_{e,t}-c_{k(e,t)})^2$.
The autoregression minimizes
$\sum_{e,t}\omega_{e,t}(Y_{e,t}-c_{k(e,t)}-aY_{e,t-1})^2+0.05a^2$
subject to $|a|\leq0.95$, with unpenalized phase intercepts.
The return filter uses the fitted clock and starts at zero before the
eleven warmup returns, with
\begin{equation}\label{eq:price_filter}
 f_{e,t}=c_{k(e,t)}+0.50\mu_{e,t-1},
 \qquad
 \mu_{e,t}=0.325\mu_{e,t-1}+0.35(Y_{e,t}-c_{k(e,t)}).
\end{equation}
Predictions precede their targets. At a fixed origin, the autoregression
substitutes raw predictions for later lags, the filter propagates $\mu$
with persistence $0.50$ without new observations, and the unit-lag
benchmark repeats the last observed return. Output calibration enters
neither state recursion.

The first two training cycles initialize four expanding validation folds,
each using only earlier completed cycles. For their daily predictions
$f_{e,t}$, raw endpoint predictions $F_e$, endpoints $Z_e=\sum_tY_{e,t}$,
and weights $\omega_{e,t}=1/(4n_e)$, use
\[
 g_d=\frac{\sum_{e,t}\omega_{e,t}Y_{e,t}f_{e,t}}
            {\sum_{e,t}\omega_{e,t}f_{e,t}^2},
 \qquad
 g_F=\frac{\sum_eZ_eF_e}{\sum_eF_e^2}.
\]
Negative slopes are allowed. Refit predictors on all six training cycles
while fixing calibrations. The filter gives $g_d=0.5905$ and
$g_F=-0.02059$. Centered variance matching on these validation
predictions gives $3.7037$ for the null comparison below.

For $J=|\mathcal E|$ evaluation cycles, daily errors
$d_{e,t}=Y_{e,t}-\widehat Y_{e,t}$, and fixed-origin predictions
$\widehat Z_{e|O}$, losses are
$L_d=J^{-1}\sum_{e\in\mathcal E}n_e^{-1}\sum_td_{e,t}^2$ and
$L_F=J^{-1}\sum_{e\in\mathcal E}(Z_e-\widehat Z_{e|O})^2$.
Basis-point MSE multiplies each cycle's normalized squared error by
$10^8\widehat v_e$ before averaging. RMSE takes the square root afterward.
Sequential path MSE averages $(\sum_{t=1}^hd_{e,t})^2$ over targets and
cycles. Endpoint correlation is separate. Paired intervals use 20,000
whole-cycle bootstrap samples conditional on fitted rules, assume
exchangeable cycles, and exclude parameter-refitting uncertainty.

\subsection{Sensitivity to calibration and large returns}
Only four validation pairs determine $g_F$. May 2021 contributes $63.6\%$ of its denominator and opposes the other numerator terms. Table~\ref{tab:endpoint_influence} omits each pair while fixing the final predictor, other calibrations, and evaluation sample. The changes show imprecise endpoint calibration.

\begin{table}[htbp]
\centering\small
\caption{Calibration and large-return sensitivities. All MSEs use pre-event variance and equal cycle weights. Panel A omits one validation pair when estimating the endpoint multiplier. Panel B neutralizes stock-return components exceeding $60\%$ in absolute value and repeats risk estimation and fitting.}
\label{tab:endpoint_influence}\label{tab:price_jump_sensitivity}
\begin{tabular}{lrrrr}
\toprule
\multicolumn{5}{l}{Panel A. Endpoint calibration, zero MSE $34.951$}\\
Omitted pair & $\sum F_e^2$ & $g_F$ & MSE & MSE minus zero\\
\midrule
None & 74.104 & $-0.02059$ & 35.324 & $+0.374$\\
May 2021 & 26.954 & $0.72295$ & 26.013 & $-8.938$\\
November 2021 & 67.584 & $-0.02979$ & 35.494 & $+0.543$\\
May 2022 & 72.224 & $-0.14159$ & 37.654 & $+2.704$\\
November 2022 & 55.550 & $-0.21285$ & 39.133 & $+4.183$\\
\midrule
\multicolumn{5}{l}{Panel B. Daily loss after neutralizing large stock returns}\\
Neutralized components & Zero MSE & Filter MSE & \multicolumn{2}{r}{Difference}\\
\midrule
None & 0.960 & 0.975 & \multicolumn{2}{r}{$+0.015$}\\
All flagged & 1.143 & 1.166 & \multicolumn{2}{r}{$+0.023$}\\
Risk observations & 1.261 & 1.279 & \multicolumn{2}{r}{$+0.018$}\\
Evaluation targets & 0.850 & 0.863 & \multicolumn{2}{r}{$+0.012$}\\
\bottomrule
\end{tabular}
\end{table}

The filter's daily MSE minus zero remains positive when any evaluation
cycle is omitted, ranging from $0.0062$ to $0.0267$. Omitting a year gives
$-0.0066$ to $0.0367$. The covariance sensitivity gives daily
$R^2=-1.91\%$ for the filter and $-0.69\%$ for the autoregression.

The large-return sensitivities fix constituents, weights, hedges, and dates while repeating risk estimation, normalization, fitting, and calibration. Neutralizing any single flagged return leaves the
daily difference positive, from $0.0108$ to $0.0174$. Endpoint differences
change sign when all flagged components are neutralized. This measures
sensitivity without treating large returns as errors.

\subsection{A null for the sequential filter}\label{app:filter_null}
For $u_t=f_t-c_t$, $z_t=Y_t-c_t$, $\phi=0.325$, and $b=0.175$,
\eqref{eq:price_filter} gives
\[
 u_{t+1}=\phi u_t+bz_t,
 \qquad
 \sum_{t=1}^H u_t
 =\frac{b}{1-\phi}\sum_{t=1}^H z_t
   -\frac{u_{H+1}-u_1}{1-\phi}.
\]
The identity includes the warmup state and fitted clock. It explains cumulative tracking under zero conditional-mean returns.

The null draws independent $N(0,s_e^2)$ basket returns with the original risk-sample sizes, eleven warmup observations, and target lengths. Each of $10{,}000$ replications repeats risk estimation, expanding-fold clock fitting, calibration, and final refitting on the six training and thirteen evaluation cycles. Membership and price-based hedges are fixed, excluding hedge-estimation uncertainty and cross-cycle dependence. For zero, unscaled, daily-calibrated, and variance-matched forecasts, mean daily MSEs are $\PriceNullZeroDaily$, $\PriceNullFilterDaily$, $1.048$, and $2.124$. Corresponding path MSEs are $\PriceNullZeroPath$, $\PriceNullFilterPath$, $12.528$, and $25.798$. Variance matching can amplify a fitted clock. Positive scaling preserves endpoint correlation, while negative calibration reverses its sign.

\input{sections/transfer_results}

%% file: sections/transfer_results.tex
\subsection{Transfer of the frozen specification}\label{app:transfer}
We also apply the MSCI specifications and their 2020--2022 transformations,
coefficients, and output multipliers to three annual Nasdaq-100 reviews
in 2023--2025 and twelve quarterly S\&P 500 reviews from 2023
through September 2026. These checks use no new-family fitting.
Table~\ref{tab:transfer} reports the evaluation sample, including the
families that do not reproduce the MSCI pattern. The transfer baskets
contain additions and deletions, including S\&P migrations. Unlike the
MSCI baskets, they exclude continuing-member reweights.

\begin{table}[htbp]
\centering\small
\caption{Frozen phase-aware specification across index families. Each RMSE
uses pre-event basket-standard-deviation units and equal cycle weights.
Endpoint errors concern the endpoint of a sequentially updated path,
not a fixed-origin forecast.}
\label{tab:transfer}
\begin{tabular}{lrrrrr}
\toprule
Family & Cycles & Targets & Daily RMSE & Path RMSE & Endpoint RMSE\\
\midrule
MSCI & \FlowCompleteCycles & \FlowCompletedTargets & \FlowPhaseDailyRMSE & \FlowPhasePathRMSE & \FlowPhaseEndpointRMSE\\
Nasdaq-100 & 3 & 43 & 1.532 & 1.907 & 2.707\\
S\&P 500 & 12 & 236 & 1.643 & 5.998 & 8.259\\
\bottomrule
\end{tabular}
\end{table}

For Nasdaq-100, path MSE is $83.1\%$ below zero, but endpoint RMSE exceeds
the MSCI value. For S\&P 500, path MSE is $47.0\%$ above zero. In both
families, daily RMSE exceeds that of the zero forecast. The zero-benchmark values are $1.286$
and $1.193$, respectively. The latent-filter diagnostic gives different
path results, so these numbers do not establish a universal ranking of
specifications across index families.

The archived fit thresholds required path RMSE no larger than $2.0151$,
endpoint RMSE no larger than $1.1913$, and a path-MSE reduction of at least
$80.45\%$. Those
thresholds remain fixed from the original thirteen-cycle MSCI comparison. They are
descriptive comparison thresholds, not significance tests. Neither
transfer family satisfies all three thresholds. All scored-family outcomes
are reported here irrespective of those thresholds.

Eligible constituents represent at least $80\%$ of capped flow in each leg.
Complete-window
price and volume screens and final flow snapshots make these comparisons
retrospective. Mixed constituent announcements use the latest verified
announcement within the review, shortening the measured window for
Nasdaq-100 in December 2023. Different
constituents, flow definitions, sample sizes, and window lengths limit
comparisons of absolute RMSE across families.